\documentclass{raa}

\AtBeginDvi{}
\usepackage[no-math]{fontspec}
\usepackage{graphicx}             
\usepackage{natbib}
\usepackage{amssymb,amsmath}
\usepackage{fancyvrb}
\bibpunct{(}{)}{;}{a}{}{,}

\usepackage[pagebackref=true,hidelinks]{hyperref}

\begin{document}

  \title{Modeling Observed Spacecraft Glints with Localized Specular Patches
}

   \volnopage{Vol.0 (20xx) No.0, 000--000}      
   \setcounter{page}{1}          

   \author{Jia-Sheng Zhong 
      \inst{1,2}
   \and Ru-Feng Tang 
      \inst{1}
   \and Rong-Wang Li 
      \inst{1}
   \and Hui Li 
      \inst{3}   
    \and Yong-Zhang Yang 
      \inst{1}
   }

   \institute{Yunnan Observatories, Chinese Academy of Sciences, Kunming 650216, China; {\it lirw@ynao.ac.cn}\\
        \and
             University of Chinese Academy of Sciences, Beijing 100049, China\\
        \and
             National Key Laboratory of Automatic Target Recognition, National University of Defense Technology, Changsha 410073, China\\
\vs\no
   {\small Received 20xx month day; accepted 20xx month day}}

\abstract{Detailed spacecraft geometry, attitude evolution, and surface optical properties are often unavailable, which limits high-fidelity modeling of unresolved spacecraft light curves. We present an observation-guided coarse-to-local BRDF forward modeling strategy that separates the dominant light curve morphology from localized transient glints. The method is applied to Starlink-2706, ChinaSat 18, and TOPEX/Poseidon and compared directly with Mini-MegaTORTORA observations. Simplified global models reproduce the broad brightness trends and the main periodic or quasi-periodic variations, while localized specular patches generate narrow brightness enhancements near the selected peaks that are absent or underestimated in the nominal simulations. A cross-pass analysis of Starlink-2706 shows that the response of a fixed patch depends on the observation and attitude geometry, while systematic changes in the inferred patch normals may provide auxiliary constraints on spacecraft yaw or component orientation. Because the patches are constructed with guidance from the observed peaks, the reconstructed glints are not independent predictions. The patch properties should therefore be interpreted as effective representations of unresolved reflective regions, not as unique identifications of physical spacecraft components. This approach provides a practical intermediate representation between simplified box-wing models and high-fidelity simulations that require detailed geometric, dynamical, and optical information.
}

   \authorrunning{J.-S. Zhong, R.-F. Tang, R.-W. Li, H. Li, \& Y.-Z. Yang }            
   \titlerunning{Modeling Observed Spacecraft Glints with Localized Specular Patches}  

   \maketitle

%
%
\section{Introduction}           
\label{sect:intro}
Photometric observations provide an important means of characterizing resident space objects (RSOs) that cannot be spatially resolved by ground-based telescopes (\citealt{Qashoa2023}). The measured light curve depends on the object geometry, attitude motion, surface Bidirectional Reflectance Distribution Function (BRDF), illumination direction, and viewing direction (\citealt{Spurbeck2018, Spurbeck2021}). It can therefore contain information about the physical configuration and dynamical state of a spacecraft (\citealt{Wetterer2009, Holzinger2014, Coder2018}). Extracting this information requires a forward model that connects these physical properties to the observed brightness. In practice, however, detailed spacecraft geometry and accurate optical properties are often unavailable. This is particularly common for commercial, anomalous, and inactive spacecraft. The lack of reliable prior information remains a major obstacle to physically realistic light curve modeling.

Previous studies have sought to improve the fidelity of spacecraft photometric models mainly by refining their geometric and surface reflectance descriptions. Geometric fidelity can be increased by using detailed computer-aided design models when reliable information about spacecraft dimensions, component layouts, and surface orientations is available (\citealt{Willison2015}). Surface reflectance descriptions can be improved in several ways. Reflectance parameters may be assigned empirically from known material types, obtained from laboratory measurements of material optical properties, or constrained directly from photometric observations. For example, laboratory-measured material properties have been incorporated into physically based spacecraft reflectance models (\citealt{Meyer2024}). Empirical BRDF parameters have also been fitted to multi-angle observations of Starlink satellites (\citealt{Fankhauser2023}), and large photometric data sets have been used to refine the brightness contributions of the main spacecraft surfaces (\citealt{Lu2024}). The observation-constrained studies demonstrate the value of combining physical models with observations. Collectively, the studies mentioned above show that model accuracy depends strongly on the available geometric and optical information. For many RSOs, the principal surfaces can be represented approximately, but smaller reflective structures remain unknown.

This limitation is important because different features in an observed light curve may require different levels of geometric detail in the forward model. Large-scale brightness trends and periodic or quasi-periodic variations are mainly governed by the global spacecraft geometry, attitude motion, dominant reflecting surfaces, and the evolving illumination and viewing geometry. A simplified box-wing model or otherwise reduced global model may therefore reproduce the overall morphology of an observed light curve even when many structural details are unavailable. Narrow, short-duration brightness enhancements require more specific reflection conditions. Such glints occur when the normal of a localized reflective region becomes closely aligned with the half-vector between the illumination and viewing directions (\citealt{Matsushita2019}). Global and localized photometric features may thus require model structures at different spatial scales.

Previous studies have shown that glints contain useful information about localized reflecting structures. Sequences of glints observed under changing illumination and viewing geometries have been used to constrain the possible locations and orientations of reflective spacecraft components (\citealt{Hall2013}). The geometric condition associated with glint occurrence has also been used to improve photometric attitude estimation (\citealt{Matsushita2019}). Polarimetric observations can provide additional constraints on the orientation and optical properties of the reflecting surfaces (\citealt{Wiersema2022}). However, a glint in a single unresolved light curve does not by itself uniquely identify the responsible physical component. The measured brightness contains the combined contribution of all illuminated and visible surfaces. Different surfaces may satisfy similar specular reflection conditions under different attitude configurations. \cite{Matsushita2019} showed that glint occurrence is governed primarily by the angular separation between a surface normal and the half vector, whereas the apparent area and specular reflectance affect the peak magnitude and profile. This means that the observed peak amplitude and shape also do not uniquely determine the physical area or material properties of the reflecting region. For a model containing multiple surfaces, identifying the surface responsible for a glint generally requires additional dynamical or observational constraints (\citealt{Matsushita2019}). A glint can nevertheless constrain a possible orientation of a reflecting region under an adopted attitude and illumination and viewing geometry, even when the actual component cannot be uniquely identified.

These considerations suggest a practical alternative to constructing a complete detailed spacecraft model from the outset. A simplified global model can first be used to reproduce the dominant light curve morphology. Local corrections can then be introduced only where the nominal model fails to represent observed short-duration features. This approach preserves the physical relation between spacecraft orientation and reflected brightness, while reducing the need for unavailable structural details. The local corrections should not be interpreted as recovered spacecraft components. Instead, they provide effective representations of unresolved reflective structures within the forward model.

In this work, we develop an observation-guided coarse-to-local method based on this idea. We first construct a nominal model using a simplified spacecraft geometry, an effective attitude configuration, and representative BRDF parameters. This model is used to reproduce the broad trend or dominant periodic structure of the observed light curve. We then introduce localized highly specular patches to represent narrow glints that are absent from the nominal simulation. For each selected observed peak, the illumination and viewing directions are used to calculate the specular half-vector. This direction is transformed into the spacecraft body frame under the adopted attitude and assigned to the patch normal. The patch area and BRDF parameters are then adjusted to reproduce the approximate peak amplitude and temporal width. Because the patch normal is derived from the observed peak time, the timing of the corresponding simulated glint is imposed by construction. The method reconstructs selected glints within a physical reflection model; it does not independently predict their occurrence or uniquely recover the responsible spacecraft component.

We apply this method to Starlink-2706, ChinaSat 18, and TOPEX/Poseidon. The three targets represent nominally controlled, anomalous, and inactive spacecraft, respectively. Their light curves also contain different large-scale brightness patterns and short-duration features. Synthetic light curves are compared directly with observations from the Mini-MegaTORTORA (MMT-9) optical monitoring system\footnote{http://mmt.favor2.info/satellites} (\citealt{Karpov2016}). The contributions of this work are threefold. First, we establish a BRDF-based forward framework and compare its simulations directly with observed light curves of three spacecraft. Second, we examine whether simplified global models can reproduce the dominant observed variations despite incomplete geometric and optical information. Third, we introduce an observation-guided correction method in which localized highly specular patches are added to represent reflective regions that are unresolved in the nominal spacecraft geometry. We further examine the behavior of the Starlink patches across different passes and discuss the implications for possible spacecraft yaw and component orientation. The resulting framework provides an effective intermediate model between a simple box-wing representation and a high-fidelity spacecraft model that requires detailed structural and material data.

\section{BRDF-Based Photometric Model}
\label{sect:BRDF-Based Photometric Model}

\subsection{Surface Reflectance and Apparent Magnitude}
\label{sect:Surface Reflectance and Apparent Magnitude}
\begin{figure}[!htbp]
   \centering
   \includegraphics[width=\textwidth, angle=0]{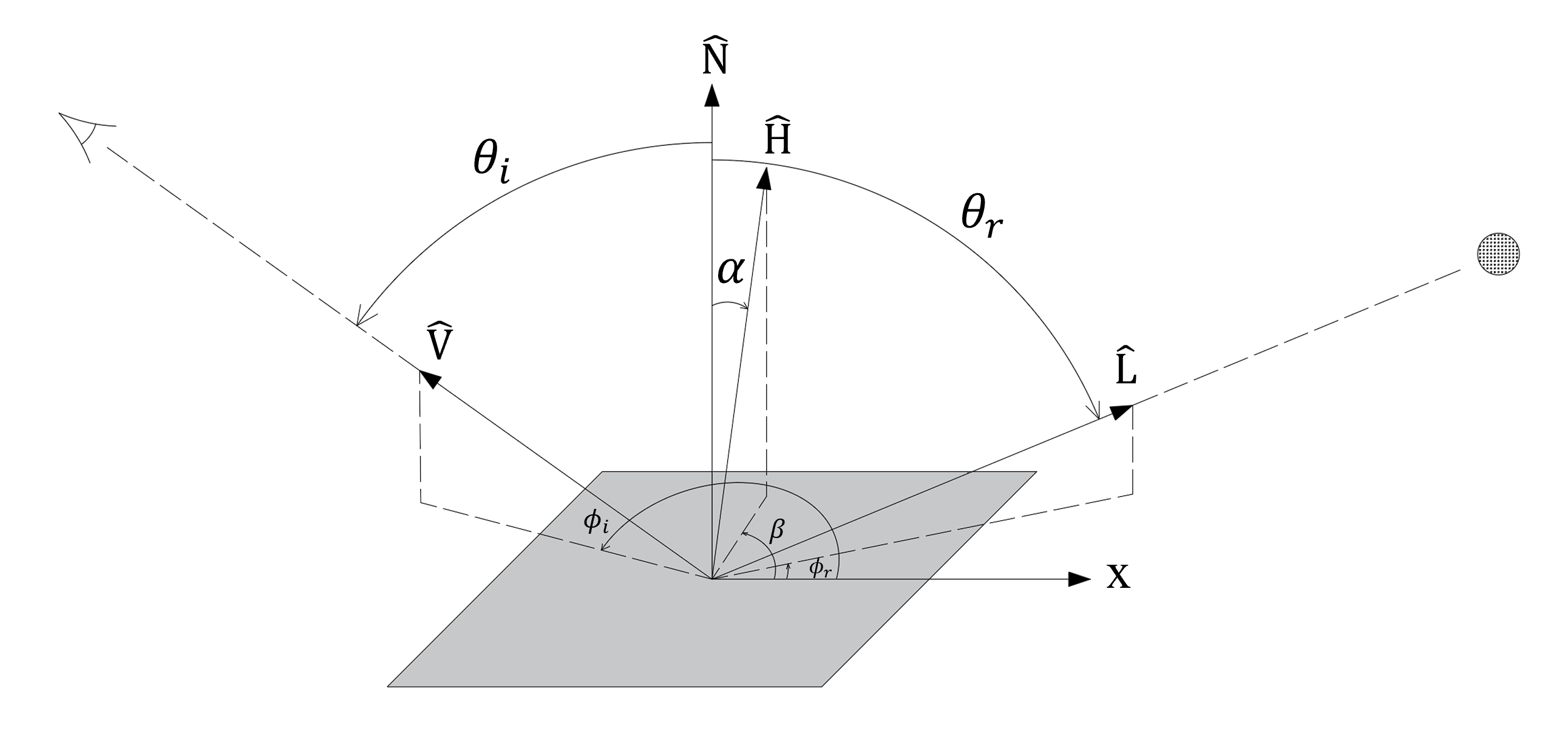}
   \caption{Reflection geometry. }
   \label{Fig1}
   \end{figure}

We model each satellite as a collection of opaque planar surfaces. The interaction between incident light and each surface is described by the BRDF, which characterizes how light is reflected given a surface normal direction $\hat{\mathbf{N}}$, an illumination direction $\hat{\mathbf{L}}$, and an observation direction $\hat{\mathbf{V}}$, as illustrated in Figure~\ref{Fig1}. The BRDF is defined as
\begin{equation}
f_r (\theta_i,\phi_i;\theta_r,\phi_r;\lambda)=\frac{dL_r (\theta_r,\phi_r)}{dE_i (\theta_i,\phi_i)}
\end{equation}
where $dL_r$ is the reflected radiance in $\mathrm{W\cdot m^{-2}\cdot sr^{-1}}$ and $dE_i$ is the irradiance in $\mathrm{W\cdot m^{-2}}$. The half-vector between the illumination and viewing directions is defined as

\begin{equation}
\hat{\mathbf{H}}=\frac{\hat{\mathbf{L}}+\hat{\mathbf{V}}}{\left\|\hat{\mathbf{L}}+\hat{\mathbf{V}}\right\|}
\end{equation}
which is commonly used in analytical BRDF formulations (\citealt{Duvenhage2013}). This direction is important for specular reflection, because a surface produces a strong specular response when its normal is close to $\hat{\mathbf{H}}$.

A wide range of reflectance models can be used to describe surface scattering, but many can be expressed within a unified framework where the BRDF is decomposed into diffuse and specular components:
\begin{equation}
f_r=dR_d+sR_s
\end{equation}
where $R_d$ and $R_s$ denote the diffuse and specular bidirectional reflectance functions, and $d$ and $s$ represent their corresponding weighting coefficients, satisfying $d+s=1$. In this paper, we use the Ashikhmin–Shirley BRDF model (\citealt{Ashikhmin2000}). The diffuse and specular components are given by

\begin{equation}
R_d=\frac{28\rho}{23\pi}\left(1-sF_0\right)\left\{1-\left(1-\frac{\hat{\mathbf{N}}\cdot\hat{\mathbf{L}}}{2}\right)^5\right\}\left\{1-\left(1-\frac{\hat{\mathbf{N}}\cdot\hat{\mathbf{V}}}{2}\right)^5\right\}
\label{eq:r_d}
\end{equation}
\begin{equation}
R_s=\frac{\sqrt{(n_u+1)(n_v+1)}}{8\pi} \cdot \frac{F}{(\hat{\mathbf{V}}\cdot\hat{\mathbf{H}})\max(\hat{\mathbf{N}}\cdot\hat{\mathbf{L}},\hat{\mathbf{N}}\cdot\hat{\mathbf{V}})} \cdot (\cos\alpha)^{n_u(\cos\beta)^2+n_v(\sin\beta)^2}
\label{eq:r_s}
\end{equation}
where $R_d$ represents a non-Lambertian diffuse term, and the Fresnel reflectance $F$ is approximated using Schlick’s formulation (\citealt{Schlick1994}):
\begin{equation}
F=F_0+\left(\frac{1}{s}-F_0\right)\left(1-\hat{\mathbf{V}}\cdot\hat{\mathbf{H}}\right)^5
\label{eq:F}
\end{equation}

To reduce the number of free parameters in the present analysis, the diffuse reflectance and the specular reflectance at normal incidence are assumed to be equal ($\rho=F_0$), and the balance between diffuse and specular contributions is controlled by the parameter $d$. Furthermore, for simplicity, the anisotropic exponents are set equal ($n_u=n_v=n$), reducing the model to an isotropic form. When $n_u=n_v$, the model behaves much like the Phong BRDF. Compared with the classical Phong model, the Ashikhmin-Shirley model provides a more physically constrained description of surface reflection while retaining a compact analytical form. It combines diffuse and specular reflection in an energy-conserving framework and includes a Fresnel-modulated specular response. Thus, it is more physically interpretable than a purely empirical Phong model, but remains computationally efficient. This balance is useful for spacecraft light curve simulations, in which many surface contributions must be calculated repeatedly under changing illumination and viewing geometry. Even though individual surfaces are isotropic, in most cases the overall effective scatter from the satellite will be anisotropic. Under these assumptions, each surface is characterized by three parameters $(n,\rho,d)$, subject to the constraints $n>0$, $0\leq\rho\leq1$, and $0\leq d\leq1$. The space objects are assumed to be rigid, with constant surface properties throughout the simulation. The total apparent brightness of the RSO is computed by summing the reflected flux contributions from all illuminated and visible surfaces. The apparent magnitude of the object is expressed as (\citealt{Frueh2021})
\begin{equation}
m_{\rm object}=m_{\rm sun}-2.5\log_{10}\left( \frac{\sum_{i=1}^{N_{\rm facets}} A_i \,(f_r)_i \,(\hat{\mathbf{N}}_i\cdot\hat{\mathbf{L}})\,(\hat{\mathbf{N}}_i\cdot\hat{\mathbf{V}})}{r^2} \right)    
\label{eq:m_object}
\end{equation}
where $A_i$ is the area of the $i^{\rm th}$ surface, $(f_r)_i$ is the corresponding BRDF value, $r$ is the distance between the spacecraft and observer, and $m_{\rm sun}=-26.7$ mag. A surface contributes to the total brightness only when it is both illuminated by the Sun and visible to the observer, namely when $\hat{N}_i\cdot\hat{\mathbf{L}}>0$ and $\hat{N}_i\cdot\hat{\mathbf{V}}>0$. The total observed brightness is therefore determined by the combined effects of surface reflectance properties, surface orientation, illumination geometry, and observer geometry. Mutual shadowing effects between surfaces are neglected in this work.

The BRDF parameters used in this paper are representative values assigned from available material descriptions, public spacecraft information, and empirical adjustments. They are not direct laboratory measurements of the actual spacecraft surfaces. While such approximations may not fully capture the exact reflectance behavior of real surfaces, they are sufficient for analyzing general photometric trends and relative light curve characteristics. For many satellites, accurate BRDF measurements of primary surface materials are not readily available. As discussed by \cite{Fankhauser2023}, BRDF parameters can alternatively be estimated by fitting models to observed photometric data. Such fitting approaches require a sufficiently wide phase angle coverage to capture different scattering regimes (e.g., approximately $20^\circ$--$120^\circ$ in their study), which is often difficult to achieve under single station observation constraints. For certain satellite constellations, such as Starlink, it may be possible to approximate a complete phase angle distribution by combining observations from multiple satellites of the same design. Nevertheless, BRDF estimation from observational data is beyond the scope of this work but will be the focus of future exploration.

\subsection{Localized Specular Patch Representation}
\label{sect:Localized Specular Patch Representation}
The simplified global models used in this work describe only the main spacecraft body and large solar array structures. They are intended to reproduce the dominant brightness trend or periodic structure of each observed light curve. Narrow glints may remain absent because small reflective structures and local variations in surface properties are not represented. We therefore introduce localized highly specular patches into the forward modeling as an observation-guided local modification of the nominal global model.

Each patch is implemented numerically as an additional small planar surface. Physically, it is interpreted as an effective localized reflective region rather than an identified spacecraft component. For the $p$th patch, we define
\begin{equation}
\mathcal{P}_p =\left\{A_p,\,\hat{\mathbf{N}}^{B}_p,\,n_p,\,\rho_p,\,d_p\right\},
\label{eq:patch_definition}
\end{equation}
where $A_p$ is the effective patch area, $\hat{\mathbf{N}}^{B}_p$ is its unit normal in the spacecraft body frame, and $(n_p,\rho_p,d_p)$ are its BRDF parameters. For a rectangular patch with side lengths $l_p$ and $w_p$, $A_p=l_pw_p$. Since mutual shadowing is neglected in the present model, the spatial position of the patch on the spacecraft does not enter the photometric calculation. 

For each selected observed glint, let $\hat{t}_p$ denote the observed sample time adopted as the glint peak. The illumination and viewing directions in the Earth-Centered Inertial (ECI) frame at this time are $\hat{\mathbf{L}}^{I}(\hat{t}_p)$ and $\hat{\mathbf{V}}^{I}(\hat{t}_p)$, respectively. The corresponding specular half vector is
\begin{equation}
\hat{\mathbf{H}}^{I}(\hat{t}_p)=\frac{\hat{\mathbf{L}}^{I}(\hat{t}_p)+\hat{\mathbf{V}}^{I}(\hat{t}_p)}{\left\|\hat{\mathbf{L}}^{I}(\hat{t}_p)+\hat{\mathbf{V}}^{I}(\hat{t}_p)\right\|}.
\label{eq:patch_half_vector}
\end{equation}

Let $\mathbf{R}_{B\rightarrow I}[\mathbf{q}(t)]$ denote the rotation matrix associated with the attitude quaternion, which transforms a vector from the spacecraft body frame to the ECI frame. The patch normal is assigned by transforming the half vector at $\hat{t}_p$ into the body frame,
\begin{equation}
\hat{\mathbf{N}}^{B}_p=\mathbf{R}_{B\rightarrow I}^{T}[\mathbf{q}(\hat{t}_p)]\hat{\mathbf{H}}^{I}(\hat{t}_p).
\label{eq:patch_normal_body}
\end{equation}

The normal of this fixed patch in the ECI frame at an arbitrary time $t$ is therefore
\begin{equation}
\hat{\mathbf{N}}^{I}_p(t)=\mathbf{R}_{B\rightarrow I}[\mathbf{q}(t)]\hat{\mathbf{N}}^{B}_p.
\label{eq:patch_normal_eci}
\end{equation}

The angular separation between the patch normal and the instantaneous half vector can then be written as
\begin{equation}
\gamma_p(t)=\cos^{-1}\left[\hat{\mathbf{N}}^{I}_p(t)\cdot\hat{\mathbf{H}}^{I}(t)\right].
\label{eq:patch_alignment}
\end{equation}

By construction,
\begin{equation}
\gamma_p(\hat{t}_p)=0.
\label{eq:patch_specular_condition}
\end{equation} The patch therefore satisfies the specular reflection condition at the selected observed peak time under the adopted attitude and observation geometry. The timing of this glint is thus constrained by the observation rather than predicted independently. The true peak time, $t_p^{\rm true}$, may differ from \(\hat{t}_p\) because of the finite temporal sampling and photometric uncertainty. A detailed quantification of this discrepancy, however, is beyond the scope of the present study.

Each patch uses the same Ashikhmin--Shirley BRDF described in Section~\ref{sect:Surface Reflectance and Apparent Magnitude}. Under the isotropic assumption adopted in this work, its BRDF is
\begin{equation}
(f_r)_p=d_p R_{d,p}+(1-d_p)R_{s,p},
\label{eq:patch_brdf}
\end{equation}
where $R_{d,p}$ and $R_{s,p}$ are evaluated from Eq.~\ref{eq:r_d}--~\ref{eq:F} using the patch parameters $n_p$ and $\rho_p$. Its contribution to the brightness factor entering Eq.~\ref{eq:m_object} is
\begin{equation}
\Phi_p(t)=
\begin{cases}
\dfrac{A_p(f_r)_p\left[\hat{\mathbf{N}}^{I}_p(t)\cdot\hat{\mathbf{L}}^{I}(t)\right]\left[\hat{\mathbf{N}}^{I}_p(t)\cdot\hat{\mathbf{V}}^{I}(t)\right]}{r^2(t)},
&
\begin{array}{@{}l@{}}
\text{if }
\hat{\mathbf{N}}^{I}_p(t)\cdot\hat{\mathbf{L}}^{I}(t)>0
\ \text{and}\
\hat{\mathbf{N}}^{I}_p(t)\cdot\hat{\mathbf{V}}^{I}(t)>0,
\end{array}
\\[14pt]
0,
&
\mathrm{otherwise}.
\end{cases}
\label{eq:patch_flux}
\end{equation}

The patch response therefore remains controlled by the spacecraft attitude and the illumination and viewing geometry. The patches occupy only localized regions of the model and are assigned strongly concentrated specular responses. Its contribution is generally small away from the specular condition but can increase sharply when its normal approaches the specular half vector. If $\Phi_{\rm nominal}(t)$ denotes the summed contribution from the nominal spacecraft surfaces, the patch modified apparent magnitude is
\begin{equation}
m_{\rm object}(t)=m_{\rm sun}-2.5\log_{10}\left[\Phi_{\rm nominal}(t)+\sum_{p=1}^{N_{\rm patch}}\Phi_p(t)\right].
\label{eq:patch_total_magnitude}
\end{equation}

The patches are introduced sequentially . Starting from the nominal simulation, we first select a prominent observed glint that is absent or substantially underestimated. A patch normal is constructed from the half vector at that peak time, and the modified light curve is compared again with the observation. Additional patches are introduced only when another prominent glint remains unrepresented. In the three applications considered here, two patches were sufficient to generate glints near the principal observed peak locations over the analyzed interval. No additional patches were introduced because the aim was to represent the main transient features rather than to fit every fluctuation in the observed light curve.

Once the patch normal is specified, $A_p$, $n_p$, $\rho_p$, and $d_p$ are adjusted to reproduce the approximate amplitude and temporal width of the corresponding feature. The peak strength is controlled jointly by the patch area and the BRDF parameters. The parameters \(\rho_p\) and \(d_p\) regulate the relative strength of the reflected components, while \(n_p\) primarily controls the angular concentration of the specular lobe. Because \(n_p\) also enters the normalization of the specular term, these effects are not completely independent. The temporal width of the simulated glint further depends on the rate at which \(\gamma_p(t)\) changes near the specular condition (\citealt{Hinks2016}). These parameters therefore describe an effective reflective region within the adopted model and should not be interpreted as a unique measurement of a physical spacecraft component. Their physical interpretation and the limitations are discussed in Section~\ref{sect:interpretation of the localized specular patch results}.

\section{Attitude Representation and Propagation}
\label{sect:Attitude Representation and Propagation}
The spacecraft attitude is represented using a unit quaternion, which provides a compact and singularity-free parameterization of three-dimensional rotations. A quaternion consists of four elements and can be expressed as
\begin{equation}
\mathbf{q}=\begin{bmatrix}\boldsymbol{\xi} \\ q_4\end{bmatrix}    
\end{equation}
where the vector part $\boldsymbol{\xi}=[q_1,q_2,q_ 3]^T$ and the scalar part $q_4$ are defined as
\begin{equation}
\boldsymbol{\xi}=\hat{\mathbf{e}} \sin\frac{v}{2}
\end{equation}
\begin{equation}
q_4=\cos\frac{v}{2}
\end{equation}
where $\hat{\mathbf{e}}$ is the unit Euler rotation axis and $v$ is the rotation angle (\citealt{Markley2014}). In this paper, the quaternion represents the rotation from the spacecraft body frame to the ECI frame. The corresponding rotation matrix is denoted by \(\mathbf{R}_{B\rightarrow I}(\mathbf q)\). The ECI frame is defined with the $X$-axis pointing toward the vernal equinox, the $Z$-axis aligned with the Earth's rotation axis, and the $Y$-axis completing the right-handed coordinate system.

For cases with prescribed rotational motion, the attitude is propagated using the quaternion kinematic equation
\begin{equation}
\dot{\mathbf{q}} = \frac{1}{2} \,\mathbf{\Omega}(\boldsymbol{\omega}) \mathbf{q}
\end{equation}
where $\boldsymbol{\omega} = [\omega_x, \omega_y, \omega_z]^T$ is the angular velocity vector expressed in the body frame, and
\begin{equation}
\mathbf{\Omega}(\boldsymbol{\omega}) =
\begin{bmatrix}
0 & \omega_z & -\omega_y & \omega_x \\
-\omega_z & 0 & \omega_x & \omega_y \\
\omega_y & -\omega_x & 0 & \omega_z \\
-\omega_x & -\omega_y & -\omega_z & 0
\end{bmatrix}
\end{equation}
is the quaternion propagation matrix (\citealt{Wertz1978}). Given an initial attitude quaternion and a prescribed body-frame angular velocity vector, the spacecraft orientation is obtained by numerical integration of the kinematic equation throughout the simulation interval.

The attitude configurations adopted in this work are not intended to provide unique reconstructions of the true spacecraft attitude states. Instead, they are effective baseline configurations used to reproduce the dominant morphology of the observed light curves. For the controlled Starlink case, a nadir-pointing configuration with solar array tracking is used as the nominal global model. For ChinaSat 18 and TOPEX/Poseidon, fixed-axis rotational configurations are adopted to represent the dominant quasi-periodic or periodic variations in the observed light curves. Specific attitude parameters adopted for each satellite are described in Section ~\ref{sect:Forward Modeling and Comparison with MMT-9 Observations}. The nominal attitude configurations were selected through physically motivated assumptions and empirical trial-and-error adjustments to construct physically interpretable forward simulations under incomplete prior information. They were not obtained through formal attitude inversion. More complex motions, including nutation, precession, non-principal-axis tumbling, and time-varying control maneuvers, are beyond the scope of the present analysis. Their possible influence is discussed as a limitation in Section ~\ref{sect:model limitations}.

\section{Forward Modeling and Comparison with MMT-9 Observations}
\label{sect:Forward Modeling and Comparison with MMT-9 Observations}
\begin{figure}[!htbp]
   \centering
   \includegraphics[width=\textwidth, angle=0]{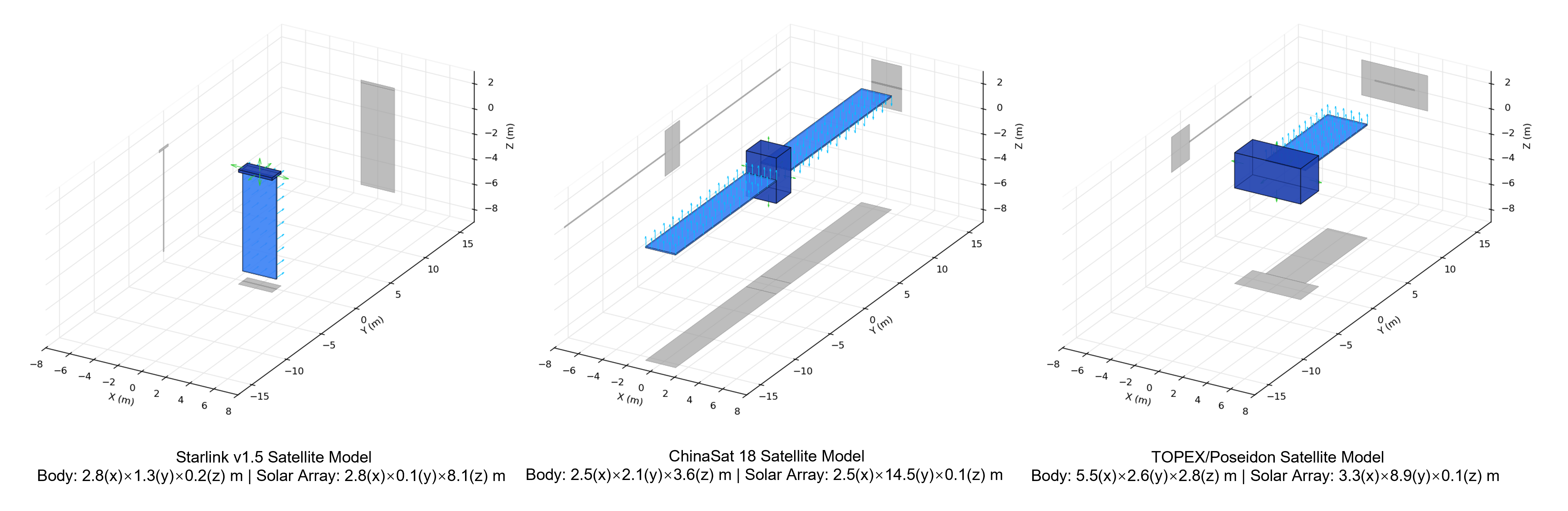}
   \caption{Satellite models of Starlink v1.5, ChinaSat 18, and TOPEX/Poseidon.}
   \label{Fig2}
   \end{figure}

In this section, the observation-guided coarse-to-local modeling strategy is applied to three spacecraft: Starlink-2706 (Starlink v1.5; NORAD: 48481), ChinaSat 18 (NORAD: 44493), and TOPEX/Poseidon (NORAD: 22076). The simplified spacecraft geometries used for the three targets are shown in Figure~\ref{Fig2}, while the BRDF parameters adopted for the nominal global spacecraft models are summarized in Table~\ref{tab:global_brdf}. The orbital propagation uses publicly available two-line element (TLE) data obtained from the CelesTrak database\footnote{https://celestrak.org/}. For each target, we first construct a simplified global model using the BRDF framework described in Section ~\ref{sect:BRDF-Based Photometric Model} and the attitude representation described in Section ~\ref{sect:Attitude Representation and Propagation}. The global model is intended to reproduce the dominant morphology of the observed light curve, such as the large-scale brightness trend or the main periodic or quasi-periodic structure. We then compare the nominal simulation with the corresponding MMT-9 observation and identify narrow glints that are absent from, or strongly underestimated by, the nominal model. Localized highly specular patches are subsequently introduced following the procedure described in Section~\ref{sect:Localized Specular Patch Representation}. The effective parameters of the localized specular patches are summarized in Table~\ref{tab:specular_patches}. The agreement between the simulated and observed light curves is quantified using the Pearson correlation coefficient ($r$) and root-mean-square error (RMSE), calculated both for the full observations and after excluding predefined narrow glint intervals identified from the observed data. The latter metrics, denoted by the subscript “global”, assess the non-glint photometric variations, while the observed-minus-calculated (O-C) residuals illustrate the temporal distribution of modeling discrepancies.

\begin{table}[htbp]
\centering
\caption{BRDF parameters adopted for the nominal global spacecraft models.}
\label{tab:global_brdf}
\begin{tabular}{llccc}
\hline
Satellite & Surface & $n$ & $\rho$ & $d$ \\
\hline
Starlink-2706
    & Main body       & 20.0  & 0.10 & 0.70 \\
    & Wing            & 100.0 & 0.20 & 0.08 \\
\hline
ChinaSat 18
    & Main body  & 50.0  & 0.25 & 0.85 \\
    & Wings      & 220.0 & 0.72 & 0.30 \\
\hline
TOPEX/Poseidon
    & Box $+X$        & 15.0  & 0.35 & 0.40 \\
    & Box $-X$        & 10.0  & 0.35 & 0.40 \\
    & Box $+Y$        & 5.0   & 0.15 & 0.40 \\
    & Box $-Y$        & 10.0  & 0.45 & 0.70 \\
    & Box $+Z$        & 15.0  & 0.30 & 0.70 \\
    & Box $-Z$        & 15.0  & 0.30 & 0.70 \\
    & Wing            & 200.0 & 0.70 & 0.20 \\
\hline
\end{tabular}
\end{table}

\begin{table}
\bc
\begin{minipage}[]{140mm}
\caption[]{Parameters of the localized highly specular patches introduced into the nominal Box-Wing models.\label{tab:specular_patches}}\end{minipage}
\setlength{\tabcolsep}{3pt}
\small
\resizebox{\textwidth}{!}{%
\begin{tabular}{lcccccc}
\hline\noalign{\smallskip}
Satellite Model & Patches & Normal Vector (body frame) & Size ($cm^2$) & $n$ & $\rho$ & $d$ \\
\hline\noalign{\smallskip}
Starlink-2706 & Patch 1 & $(-0.30507477,\ +0.27368875,\ +0.91215341)$ & 0.09 & 150000.0 & 0.45 & 0.02 \\
              & Patch 2 & $(-0.42384428,\ +0.22791708,\ +0.87658989)$ & 0.09 & 90000.0 & 0.45 & 0.02 \\
ChinaSat 18   & Patch 1 & $(-0.04683145,\ -0.96303062,\ -0.26529011)$ & 5625 & 2000.0  & 0.65 & 0.20 \\
              & Patch 2 & $(-0.96745209,\ +0.00496985,\ +0.25300544)$    & 900 & 2000.0  & 0.55 & 0.20 \\
TOPEX/Poseidon& Patch 1 & $(+0.82276244,\ +0.23984815,\ +0.51530071)$    & 1764 & 4000.0  & 0.90 & 0.20 \\
              & Patch 2 & $(-0.83103656,\ -0.20497194,\ +0.51707325)$ & 900 & 4000.0  & 0.90 & 0.20 \\
\noalign{\smallskip}\hline
\end{tabular}
}
\ec
\end{table}

\subsection{Starlink-2706}
\label{sec:starlink-2706}
Starlink satellites are currently the largest contributors to recent Low Earth Orbit (LEO) launches, making up a significant proportion of the active satellite population\footnote{https://www.keeptrack.space/deep-dive/starlink-vs-the-world/}; their sheer volume and unique flat-panel design make them a critical priority for modern Space Domain Awareness (SDA; \citealt{Frueh2021}) monitoring. In this paper, we select Starlink-2706 as an example Starlink v1.5 target. The Starlink v1.5 satellites have undergone a variety of design modifications intended to reduce optical brightness. Therefore, only the Starlink v1.5 "on station" configuration when the satellite has reached its operational altitude is considered in this work. During nominal "on station" operation, the chassis points directly nadir, and the solar array is perpendicular to the chassis and points toward the Sun (\citealt{Fankhauser2023}). The spacecraft is therefore assumed to maintain a three axis stabilized nadir-pointing attitude. In this attitude, the spacecraft body frame is aligned with the Local Vertical Local Horizontal (LVLH) frame, with the body $+Z$ axis directed toward nadir, the body $+X$ axis approximately along the velocity direction, and the body $+Y$ axis completing the right-handed coordinate system. The solar array is allowed to rotate for Sun tracking, but a physical rotation constraint is imposed. Its rotation range is limited to $-175^\circ$ to $-5^\circ$ about the $-Z$-axis direction (i.e., away from Earth). In this paper we do not model the "open book" configuration that is commonly used during orbiting raising, or any maneuvers that may be performed by the spacecraft to reduce brightness to observers in terminator illuminated conditions. The BRDF parameters adopted on Starlink-2706 are assigned empirically based on material descriptions provided in publicly available Starlink brightness mitigation reports (\citealt{Spacex2022}) and are summarized in Table~\ref{tab:global_brdf}. The TLE used for Starlink-2706 is listed in Table ~\ref{tab:tle1}.

\begin{figure}[!htbp]
   \centering
   \includegraphics[width=\textwidth, angle=0]{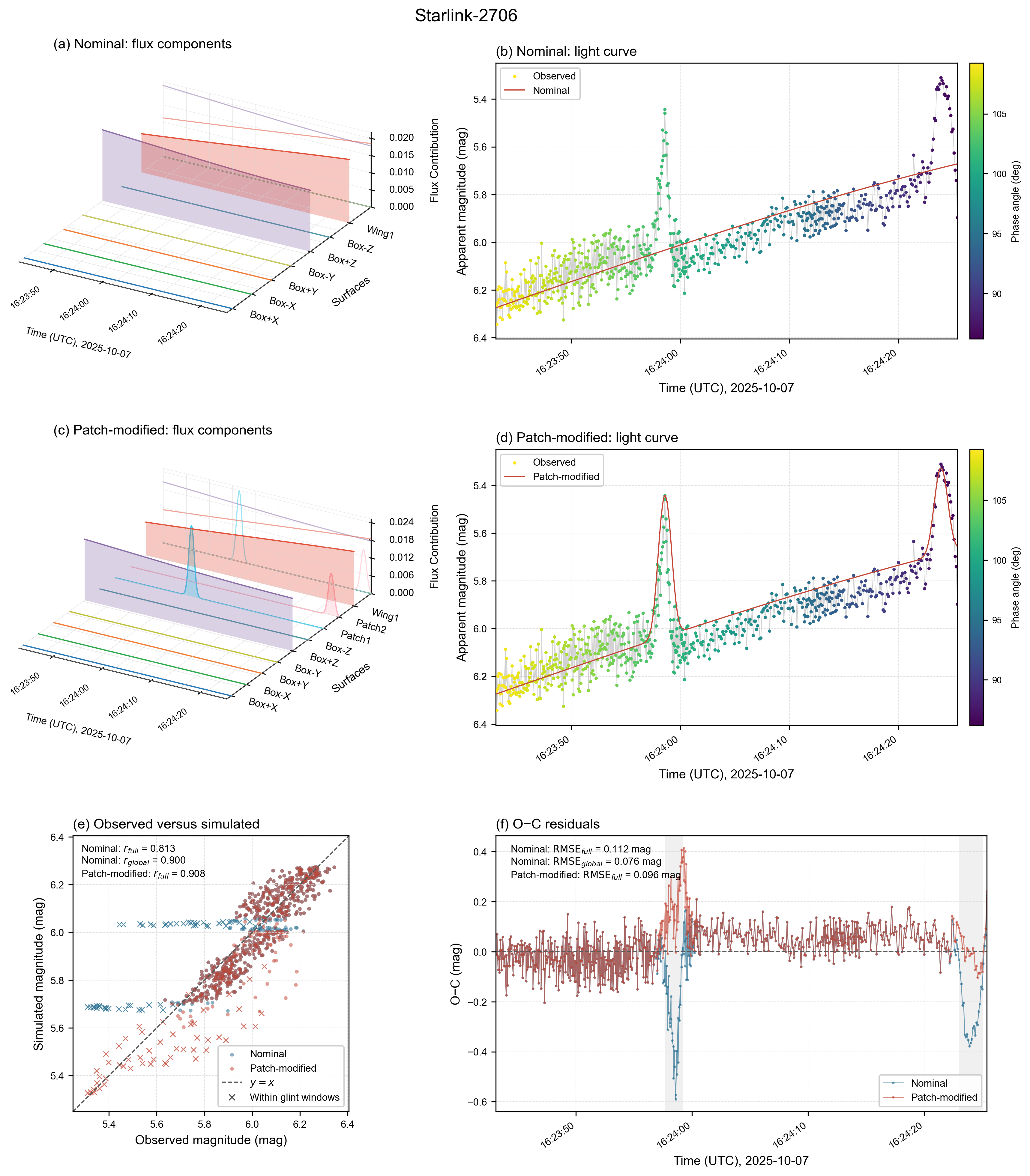}
   \caption{Photometric modeling results for Starlink-2706. Panels (a)-(b) show the surface flux contributions and light curve of the nominal global model, while panels (c)-(d) show the corresponding results after introducing localized specular patches. The observed magnitudes are color-coded by phase angle. Panel (e) compares the observed and simulated magnitudes, with the dashed line indicating perfect agreement ($y=x$). Crosses mark data points within the selected observed glint intervals. Panel (f) shows the observed-minus-calculated (O-C) residuals, with shaded regions indicating the predefined glint intervals. The Pearson correlation coefficient ($r$) and root-mean-square error (RMSE) are reported for the full light curve (subscript $\mathrm{full}$) and, where indicated, for the data excluding the selected glint intervals (subscript $\mathrm{global}$).The simulation begins at 2025-10-07 16:23:43.097000 UTC. }
   \label{Fig3}
   \end{figure}

The nominal simulation is compared with the MMT-9 light curve in Figure~\ref{Fig3} (a-b). Under the adopted geometry and BRDF parameters, the simulation reproduces the broad smooth variation of the observed light curve. The brightness evolution is mainly controlled by the changing Sun-spacecraft-observer geometry and by the contributions from the nadir-facing chassis and solar array surfaces. The other spacecraft body surfaces contribute only weakly during this observation interval. This indicates that the two principal surfaces are sufficient for constructing the global photometric baseline for this Starlink-2706 pass. This treatment is also consistent with the Starlink v1.5 modeling strategy of \cite{Fankhauser2023}, in which the nadir-facing chassis and solar array are used as the primary reflecting surfaces.

\begin{figure}[!htbp]
   \centering
   \includegraphics[width=\textwidth, angle=0]{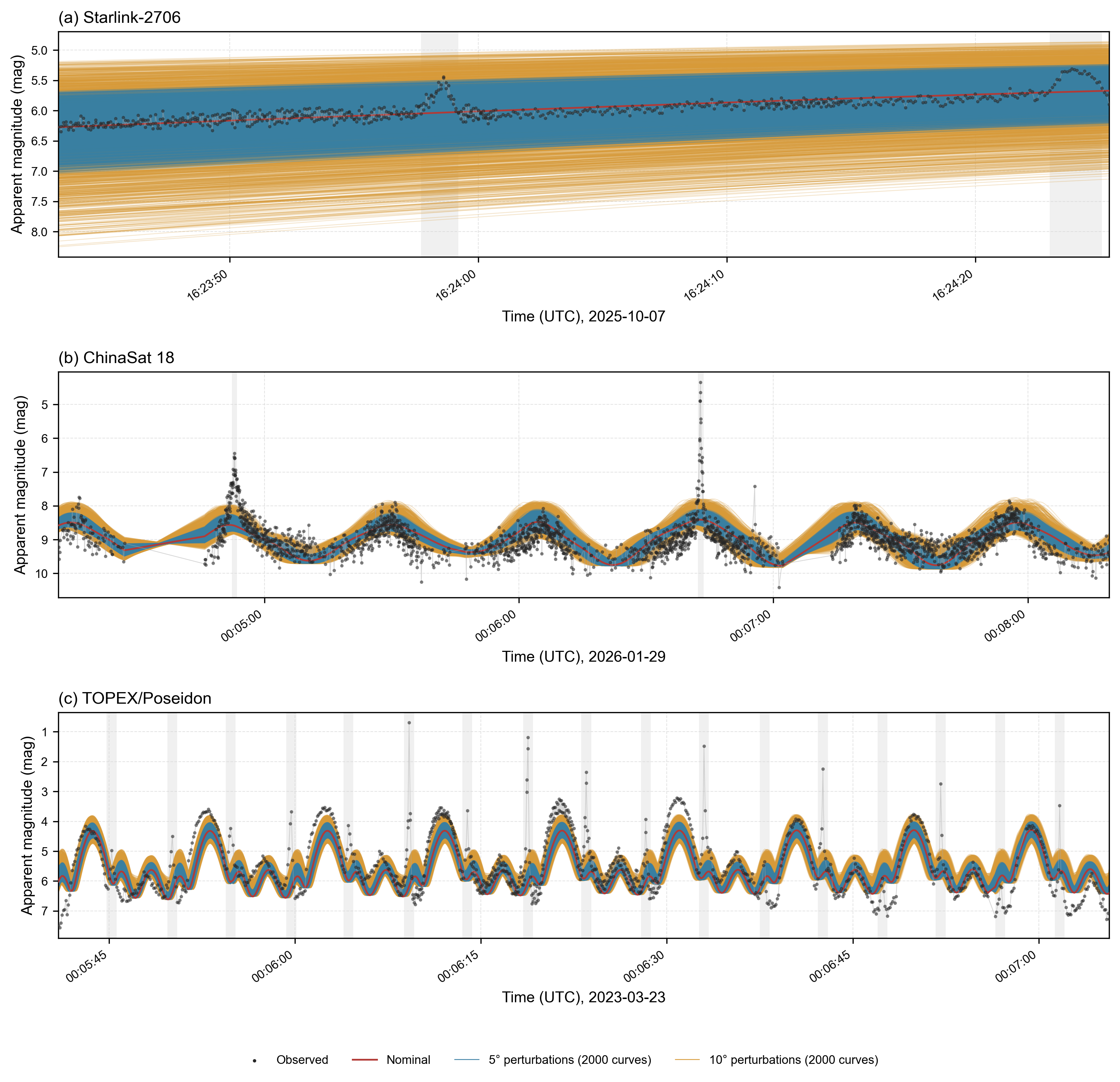}
   \caption{Attitude perturbation tests for (a) Starlink-2706, (b) ChinaSat 18, and (c) TOPEX/Poseidon. The red curves show the nominal patch-free models, while the blue and orange curves represent 2000 randomly generated realizations at the $5^\circ$ and $10^\circ$ perturbation levels, respectively. For ChinaSat 18 and TOPEX/Poseidon, the initial attitude and angular velocity were perturbed jointly, with $|\delta\boldsymbol{\theta}|\leq\alpha$ and $|\delta\boldsymbol{\omega}|T\leq\alpha$, where $\delta\boldsymbol{\theta}$ is the initial attitude rotation vector, $\delta\boldsymbol{\omega}$ is the body-frame angular velocity perturbation, $T$ is the observation duration, and $\alpha=5^\circ$ or $10^\circ$. For Starlink-2706, three-dimensional pointing perturbations were applied to the nominal LVLH-aligned attitude. The gray regions indicate the selected observed glint intervals. }
   \label{Fig4}
   \end{figure}

The observed light curve also contains two narrow brightness peaks that are not reproduced by the nominal global model. This discrepancy should not be interpreted simply as a failure of the adopted global attitude configuration. The nominal model includes only the main body and the solar array surfaces. It does not represent fine-scale structures or localized variations in surface reflectance that may be present on the actual spacecraft. \cite{Spacex2022} notes that small components can contribute to the overall brightness and that complex components may produce glints when highly specular scatter intersects Earth. To assess whether these missing peaks could arise from uncertainties in the assumed attitude, we performed additional tests with $5^\circ$ and $10^\circ$ attitude perturbations, using 2000 realizations at each level. As shown in Figure~\ref{Fig4} (a), these perturbations mainly alter the overall brightness trend without reproducing the two prominent observed glints. This supports representing the missing narrow peaks with localized specular patches under the adopted global model and tested perturbation ranges. We therefore introduce two localized highly specular patches to reconstruct the selected peaks. Their body-frame normals, patch areas and BRDF parameters are listed in Table~\ref{tab:specular_patches}. The Starlink patches use a much larger specular exponent than the patches in the other two cases. This choice is needed to reproduce the very narrow temporal widths of the two selected Starlink peaks. In the Ashikhmin-Shirley model, a larger specular exponent produces a narrower specular lobe. The value should therefore be interpreted as an effective parameter for a highly directional local reflector, not as a measured material property. The patch modified result is shown in Figure~\ref{Fig3} (c-d). The added patches generate narrow glints near the selected observed peak times while leaving the large-scale smooth trend nearly unchanged.  Quantitatively, the nominal model achieves a global correlation coefficient of $r_{\rm global}=0.900$ and an RMSE of 0.076 mag, indicating good agreement with the smooth brightness variation outside the selected glint intervals. Introducing the patches increases the full curve correlation coefficient from 0.813 to 0.908 and reduces the RMSE from 0.112 to 0.096 mag, demonstrating improved reconstruction of the observed glints while largely preserving the global brightness trend.
\begin{table}[htbp]
\centering
\caption{Two-Line element used for Starlink-2706.}
\label{tab:tle1}
\begin{minipage}{0.94\textwidth}
\begin{Verbatim}[
fontsize=\footnotesize,
frame=lines,
framerule=0.4pt,
framesep=3pt
]
1 48481U 21040BF  25280.39618342  .00000747  00000-0  69041-4 0  9997
2 48481  53.0565 170.0616 0001858  97.0413 263.0788 15.06402886243236
\end{Verbatim}
\end{minipage}
\end{table}
%

\subsection{ChinaSat 18}
ChinaSat 18 provides a representative case of spacecraft photometric modeling under incomplete prior information. The spacecraft experienced an anomaly after launch into a geostationary transfer orbit in 2019, and detailed information about its current geometry, attitude, and surface optical properties is not publicly available. We therefore construct a simplified box-wing model from the approximate configuration of the Dongfanghong-4 Enhanced (DFH-4E) platform, as shown in Figure~\ref{Fig2}. The model retains the main body and two solar arrays but does not attempt to reproduce smaller appendages or local surface details. The empirical BRDF parameters adopted for the spacecraft main body and solar arrays are summarized in Table~\ref{tab:global_brdf}. These values are empirical effective parameters used to construct the nominal global model rather than measurements of the actual spacecraft materials. The TLE used in the simulation is listed in Table~\ref{tab:tle2}.

The MMT-9 light curve contains repeated broad maxima and minima with a quasi-periodic structure. To represent this dominant morphology, we adopt a uniform fixed-axis rotational configuration as the global photometric baseline. The initial attitude quaternion is $\mathbf{q}_0=[0.000,0.000,0.537,0.843]^T$ and the body-frame angular velocity is $\boldsymbol{\omega}=[0.010,-0.012,0.040]^T$  rad/s. The initial attitude and angular velocity were selected through manual trial-and-error adjustments to approximately reproduce the dominant variation timescale, the timing of broad maxima and minima, and the overall brightness modulation of the observed light curve. No formal attitude inversion was performed. The adopted configuration should therefore be regarded as one effective representation of the observed global morphology rather than a unique estimate of the physical attitude state of ChinaSat 18. Different combinations of attitude and surface reflectance parameters can produce similar light curves within the adopted simplified geometry.

\begin{figure}[!htbp]
   \centering
   \includegraphics[width=\textwidth, angle=0]{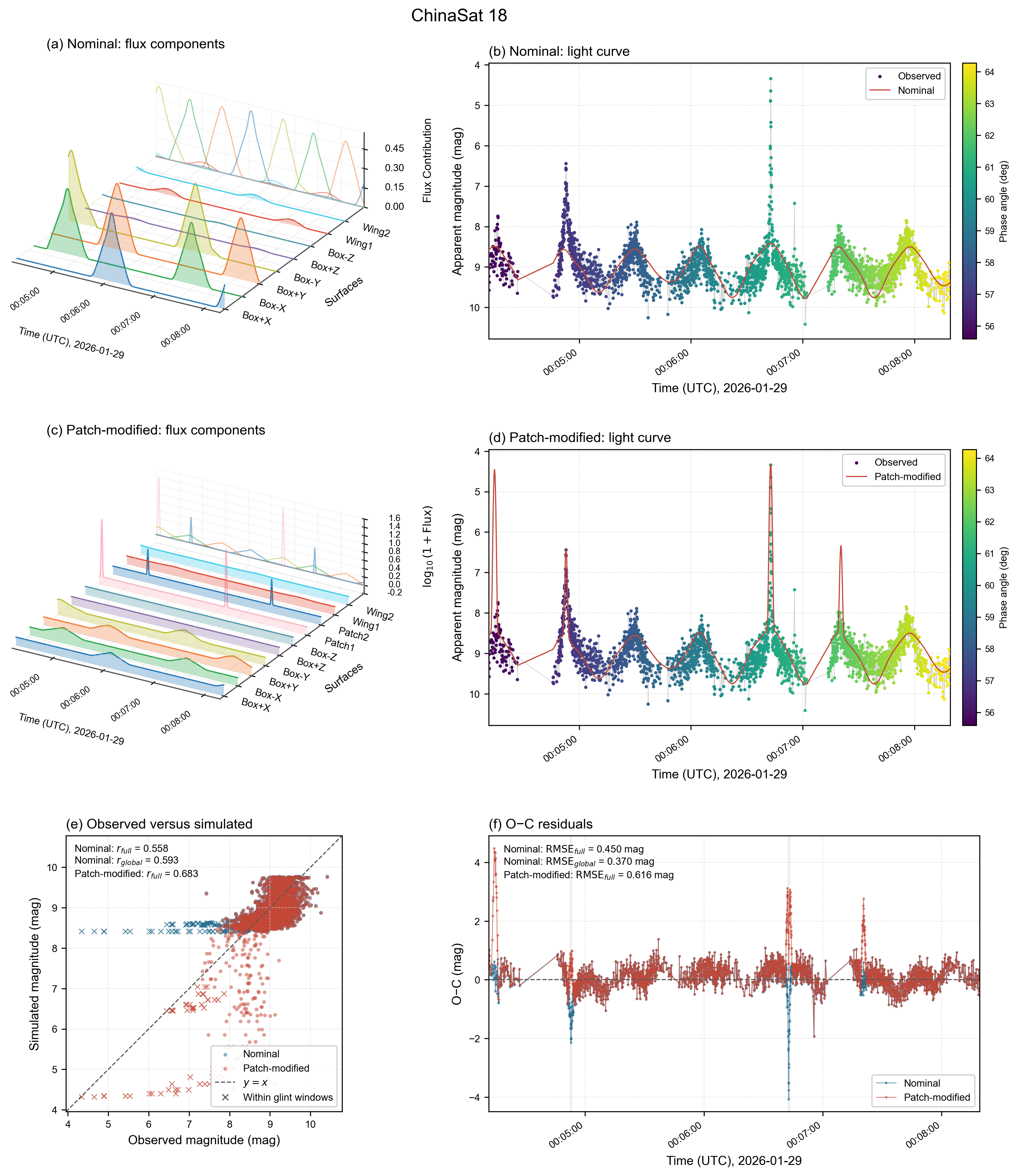}
   \caption{Photometric modeling results for ChinaSat 18 under the nominal uniform fixed-axis rotational configuration and the patch-modified model. The panel arrangement and symbols are the same as in Figure~\ref{Fig3}. The simulation begins at 2026-01-29 00:04:11.395000 UTC. }
   \label{Fig5}
   \end{figure}

The nominal simulation is compared with the MMT-9 observation in Figure~\ref{Fig5} (a-b). It reproduces the main quasi-periodic modulation and approximately describes the brightness range of the broad variations. Several simulated maxima and minima also occur at similar intervals to those in the observed curve. In the adopted model, the principal brightness variations arise mainly from the lateral bus surfaces. Under the adopted attitude and observation geometry, the Box $+Z$, Box $-Z$, and both solar array surfaces contribute much less during this interval. Although the global baseline describes the dominant light curve morphology, several narrow observed peaks are absent or underestimated in the nominal simulation.  The joint perturbation tests of the initial attitude and angular velocity, shown in Figure~\ref{Fig4} (b), indicate that variations within the tested 5° and 10° levels mainly affect the amplitudes and timing of the broad quasi-periodic modulation, without adequately reproducing the two prominent observed glints. We therefore treat the narrow peaks as local residual features and represent them with two localized highly specular patches. The body-frame normals, patch areas and BRDF parameters are listed in the Table~\ref{tab:specular_patches}. The patch modified simulation is shown in Figure~\ref{Fig5} (c-d). The nominal model yields $r_{\rm global}=0.593$ and a global RMSE of 0.370 mag, indicating moderate agreement with the broad quasi-periodic variations. Although introducing the patches increases the full curve correlation coefficient from 0.558 to 0.683, the RMSE also increases from 0.450 to 0.616 mag, mainly due to additional simulated glints without observational counterparts. Thus, the patches improve the reconstruction of selected narrow peaks but do not improve the overall photometric accuracy. The possible causes of these additional simulated peaks are discussed in Section~\ref{sect:interpretation of the localized specular patch results}.
\begin{table}[htbp]
\centering
\caption{Two-Line element used for ChinaSat 18.}
\label{tab:tle2}
\begin{minipage}{0.94\textwidth}
\begin{Verbatim}[
fontsize=\footnotesize,
frame=lines,
framerule=0.4pt,
framesep=3pt
]
1 44493U 19053A   26028.08821783  .00065564  18921-6  54136-3 0  9992
2 44493  28.3673 117.5989 6296803 179.0431 183.3436  3.70373136 64612
\end{Verbatim}
\end{minipage}
\end{table}

\subsection{TOPEX/Poseidon}
TOPEX/Poseidon is an inactive spacecraft that ceased operation in 2006 and there are no accurate publicly available predictions for it. We use a simplified model consisting of the main spacecraft body and a single solar array, as shown in Figure~\ref{Fig2}. The BRDF parameters are assigned empirically from publicly available geometry and material information provided by the NASA 3D Resources website\footnote{https://science.nasa.gov/3d-resources/}. Different parameters are used for the main body surfaces and the solar array, as summarized in Table~\ref{tab:global_brdf}. The TLE used in the simulation is listed in Table~\ref{tab:tle3}.

Previous studies indicate that the rotational motion of TOPEX/Poseidon may include substantial spin-axis precession (\citealt{Kudak2017, Kudak2024}). A complete reconstruction of this motion would require a higher-fidelity dynamical model and a formal inversion of multiple observations, which are beyond the scope of this work. We therefore adopt an inclined fixed-axis rotational configuration as a simplified representation of the spacecraft motion during this observation and use it as the nominal global baseline. The initial attitude quaternion is $\mathbf{q}_0=[0.943,-0.012,0.013,-0.332]^T$ and the body-frame angular velocity is $\boldsymbol{\omega}=[0.000,0.000,0.659]^T$ rad/s. The initial attitude were selected through manual trial-and-error adjustments to approximately reproduce the dominant variation timescale, the timing of broad maxima and minima, and the overall brightness modulation of the observed light curve. The adopted angular speed corresponds to the 9.53 s photometric timescale reported for this MMT-9 light curve. Under this configuration, the body $Z$ axis remains fixed in inertial space, pointing towards a right ascension of $87.03^\circ$ and a declination of $-51.18^\circ$. At the initial observation epoch (23 March 2023, 00:05:40.897 UTC), it makes an angle of $30.16^\circ$ with the instantaneous orbital plane. These values are used only to construct a forward model that captures the dominant quasi-periodic structure of the observed light curve rather than the detailed brightness of every rotational cycle. They should not be interpreted as a unique reconstruction of the true TOPEX/Poseidon rotational state.

\begin{figure}[!htbp]
   \centering
   \includegraphics[width=\textwidth, angle=0]{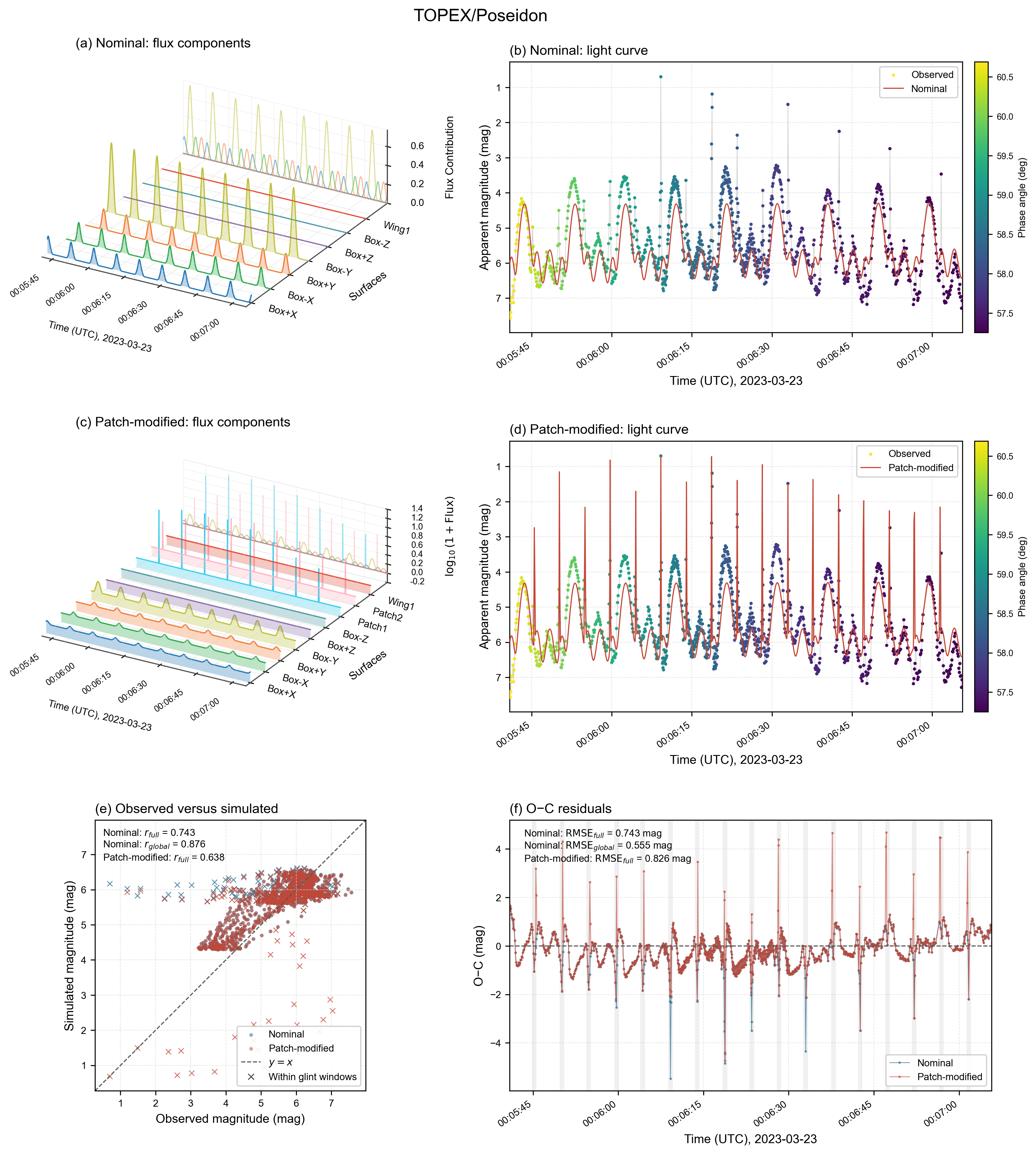}
   \caption{Photometric modeling results for TOPEX/Poseidon under the nominal inclined fixed-axis rotational configuration and the patch-modified model. The panel arrangement and symbols are the same as in Figure~\ref{Fig3}. The simulation begins at 2023-03-23 00:05:40.897000 UTC. }
   \label{Fig6}
   \end{figure}

The nominal simulation is compared with the MMT-9 light curve in Figure~\ref{Fig6} (a-b). It reproduces the principal cadence of the observed variations and approximately matches the sequence of several major maxima and minima. Under the adopted attitude and observation geometry, most of the modeled modulation arises from the lateral spacecraft body surfaces. The Box $+Z$, Box $-Z$, and solar array surfaces contribute relatively little during this interval. However, the agreement is incomplete. The simulated cycle amplitudes and slowly varying brightness level differ from the observations, and several narrow brightness peaks are absent from the nominal result. These residual differences cannot be attributed uniquely to a single source. They may reflect the combined effects of neglected spin-axis precession, inaccuracies in the attitude configuration, simplified spacecraft geometry, and empirical BRDF parameters. The agreement is therefore mainly in the temporal organization of the broad variations rather than in their absolute brightness.

The joint attitude and angular velocity perturbation tests (Figure~\ref{Fig4} (c)) further show that the tested 5° and 10° variations mainly modify the phase and amplitude of the periodic brightness modulation, without adequately reproducing the strongest observed narrow glints. We use localized highly specular patches as effective representations of  unmodeled contributions. Two patches are introduced to reconstruct selected narrow brightness peaks. Their body-frame normals, effective areas and BRDF parameters are listed in Table~\ref{tab:specular_patches}. The patch-modified simulation is shown in Figure~\ref{Fig6} (c-d). The nominal model achieves $r_{\rm global}=0.876$ and a global RMSE of 0.555 mag, indicating that it captures the dominant periodic morphology more successfully than the transient brightness enhancements. However, introducing the patches decreases the full curve correlation coefficient from 0.743 to 0.638 and increases the RMSE from 0.743 to 0.826 mag. This demonstrates that, although the patches reproduce selected narrow glints, additional specular responses without observed counterparts reduce the overall photometric agreement. The interpretation of these differences is discussed in Section~\ref{sect:interpretation of the localized specular patch results}. The comparison between the nominal and patch-modified results shows the role of the localized modification. The global simplified model accounts for the global quasi-periodic brightness structure, while the patches add selected short-duration features that are absent from the nominal geometry.
\begin{table}[htbp]
\centering
\caption{Two-Line element used for TOPEX/Poseidon.}
\label{tab:tle3}
\begin{minipage}{0.94\textwidth}
\begin{Verbatim}[
fontsize=\footnotesize,
frame=lines,
framerule=0.4pt,
framesep=3pt
]
1 22076U 92052A   23081.70124191 -.00000062  00000-0 -20520-5 0  9998
2 22076  66.0400  68.8700 0007705 272.1087 260.4325 12.81047563432019
\end{Verbatim}
\end{minipage}
\end{table}

\section{Discussion}
\label{sect:discussion}
\subsection{Cross-pass consistency analysis}
\label{sect:cross-pass consistency analysis}
\begin{figure}[!htbp]
   \centering
   \includegraphics[width=\textwidth, angle=0]{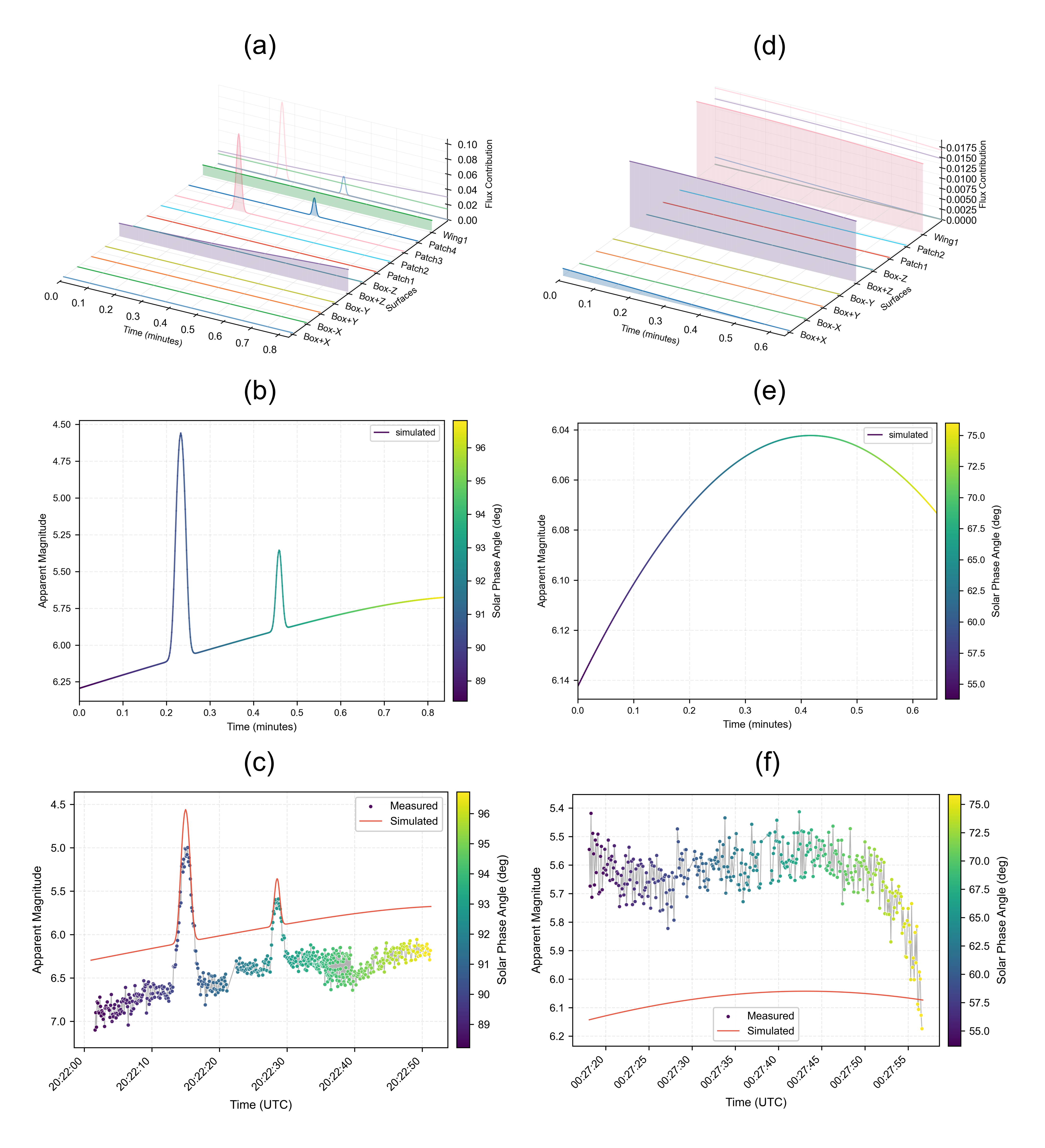}
   \caption{Simulated surface flux contributions, light curves, and comparisons with MMT-9 observations for the two additional Starlink-2706 passes. Panels (a)-(c) show the 2025 July 7 pass. The simulation begins at 2025-07-07T20:22:01.000, with a duration of 0.840 min and a time step of 0.0880 s. Panels (d)-(f) show the 2025 April 22 pass. The simulation begins at 2025-04-22T00:27:18.093, with a duration of 0.645 min and a time step of 0.1035 s. }
   \label{Fig7}
   \end{figure}

The patch configurations introduced in Section~\ref{sect:Forward Modeling and Comparison with MMT-9 Observations} are constructed from individual observed light curves. Their behavior under different illumination and viewing geometries remains uncertain. We selected Starlink-2706 for this cross-pass analysis because its nominal nadir-pointing attitude is better constrained than the rotational states of ChinaSat 18 and TOPEX/Poseidon. The analysis used the 2025 October 7 observation presented in Section~\ref{sec:starlink-2706} as the reference pass. Two additional MMT-9 observations obtained on 2025 July 7 and 2025 April 22 are used to examine the behavior of the same patches under different observation geometries. The corresponding TLE data are listed in Table~\ref{tab:cross_pass_tles}, and the simulation results are shown in Figure~\ref{Fig7}.

The two patches constructed from the 2025 October 7 observation are denoted Patch 1 and Patch 2. These patch normals and their optical parameters were first applied directly to the 2025 July 7 pass without modification. The observed light curve for this pass contains two narrow brightness peaks. However, Patch 1 and Patch 2 do not reproduce these peaks under the nominal attitude adopted in the simulation. Following the same procedure used in Section~\ref{sect:Localized Specular Patch Representation}, two additional patch normals were constructed from the half vectors at the two observed peak times. These patches are denoted Patch 3 and Patch 4, with body-frame normals listed in Table~\ref{tab:additional_patches}. They reproduce narrow brightness enhancements near the two selected peaks. The direct angular separations between Patch 3 and Patch 1 and 2 are $55.27^\circ$ and $59.44^\circ$, respectively. The corresponding separations for Patch 4 are $50.99^\circ$ and $54.79^\circ$. Viewed only through these direct angular separations, the two sets of patch normals do not show close geometric consistency under the nominal attitude model.

Several explanations are possible. The glints observed in the two passes may originate from different reflective regions. Changing illumination and viewing geometries may allow different spacecraft surfaces to satisfy the specular condition. Alternatively, the same reflective region or regions may be responsible, but their orientations may differ between the two observations. Such a change could result from a rotation of a larger structure carrying the reflective regions, or from a change in the yaw attitude of the entire spacecraft.

The two groups of patch normals nevertheless show a systematic relation. Their $Z$ components are similar, ranging from $0.856$ to $0.912$, whereas their $X$ and $Y$ components have opposite signs. When Patch 3 and Patch 4 are rotated together about the body $+Z$ axis by $-169.78^\circ$, Patch 3 approaches Patch 2 with a residual angular separation of $2.78^\circ$, while Patch 4 approaches Patch 1 with a separation of $3.27^\circ$. A single rotation therefore brings both pairs into close angular proximity. This common rotation may represent a change in the yaw attitude of the spacecraft. It may also represent the rotation of a larger structure if the two reflective regions are located on the same moving assembly. The patch comparison alone cannot distinguish between these possibilities.

The solar illumination geometry during the 2025 July 7 pass provides an independent reason to examine the possibility of whole-spacecraft yaw. The mean Sun direction in the nominal body frame is approximately $(0.2346, -0.9059, 0.3527)$. The Sun direction changes by only $1.34^\circ$ during the observation. The ideal solar array tracking angle calculated from the Sun direction projected onto the array rotation plane varies from $+68.38^\circ$ to $+69.09^\circ$. These angles lie outside the assumed mechanical range of $-175^\circ$ to $-5^\circ$. The simulated solar array is consequently fixed at the $-5^\circ$ boundary throughout the pass, and its normal remains nearly unchanged. Rotating the spacecraft about the body $Z$ axis so that the projected Sun direction approaches body $+Y$ would move the Sun into the accessible side of the solar array tracking plane. The solar-optimal yaw angle varies from approximately $-166.06^\circ$ to $-164.91^\circ$ during the observation, with a mean value of $-165.48^\circ$. Under this orientation, the ideal solar array tracking angle would be approximately $-69.35^\circ$. This value lies well within the assumed mechanical range and would allow the array normal to align closely with the Sun direction. Applying the mean solar-optimal rotation of $-165.48^\circ$ to Patch 3 and Patch 4 reduces their angular separations from Patch 2 and Patch 1 to $2.37^\circ$ and $4.57^\circ$, respectively.

The solar-optimal yaw angle of $-165.48^\circ$ is close to the $-169.78^\circ$ rotation obtained from the patch-normal comparison. The two estimates differ by approximately $4.3^\circ$. Thus, both analyses place the possible rotation within a similar range of approximately $165^\circ$ to $170^\circ$. This numerical proximity does not demonstrate that Starlink-2706 actually adopted such a yaw attitude. The true yaw strategy and the precise mechanical limits of the solar array are not publicly available. In addition, the patch normal rotation could arise from a moving component rather than from the entire spacecraft. The solar array geometry, however, specifically provides a possible physical motivation for whole-spacecraft yaw. Such a rotation could prevent prolonged operation at a solar array limit and improve the solar incidence angle. Thermal control, communication, and other operational constraints may also affect the actual yaw orientation.

The two pass-specific patch configurations also show a partial correspondence in their adopted optical parameters. Patch 1 and Patch 4 have the same area and BRDF parameters. Patch 2 and Patch 3 share a specular exponent, although Patch 3 has a larger effective area compared with Patch 2. The matching specular exponents indicate that the corresponding peaks require similar angular widths in the adopted BRDF representation. The larger Patch 3 area is used to reproduce a stronger effective reflecting contribution during the July pass. It should not be interpreted as a change in the physical size of the same rigid region. The difference may instead represent a larger effective visible contribution, several nearby regions with similar orientations, or a different reflective component. The present analysis therefore evaluates mainly the cross-pass relation between the inferred patch orientations, rather than claiming that the complete fitted patch properties identify the same physical regions.

A nonzero yaw angle may also have been present during the 2025 October 7 pass. In the nominal model, however, the ideal solar array angle changes from approximately $-56.32^\circ$ to $-52.43^\circ$ and remains within the adopted mechanical limits. A large yaw rotation is therefore not required for continuous solar array tracking in this pass. The nominal attitude is consequently retained as the reference configuration for the present analysis. It does not demonstrate that the true yaw angle was exactly zero.

The 2025 April 22 observation provides a complementary case because its measured light curve contains no obvious narrow glints. Patch 1 and Patch 2 were applied without changing their normals or optical parameters. The patch-modified simulation also produces no pronounced narrow peaks during this interval, consistent with the observed light curve. Under the nominal attitude, the angular separation between the time-dependent half vector and Patch 1 decreases from $66.24^\circ$ to $56.50^\circ$, with a mean value of $61.57^\circ$. The corresponding separation for Patch 2 decreases from $73.54^\circ$ to $63.86^\circ$, with a mean value of $68.90^\circ$. Although both separations decrease gradually, the time-dependent half vector remains sufficiently separated from both patch normals to prevent a strong specular response. The solar array is also clipped at its assumed mechanical limit during this pass. The ideal tracking angle calculated from the Sun direction projected onto the array rotation plane varies from $+26.93^\circ$ to $+29.71^\circ$, outside the allowed range of $-175^\circ$ to $-5^\circ$. The simulated array therefore remains at the $-5^\circ$ boundary. A whole-spacecraft yaw of approximately $-101.23^\circ$ to $-101.06^\circ$ would place the Sun direction on the accessible side of the array rotation plane and permit near-optimal solar tracking. This solar-optimal yaw provides a physically motivated alternative attitude for testing the patch response. Under this rotation, the angular separation between Patch 1 and the half vector varies from approximately $29.34^\circ$ to $19.64^\circ$, while the corresponding separation for Patch 2 varies from approximately $31.83^\circ$ to $22.33^\circ$. The yaw substantially reduces the separations, but neither patch approaches the specular condition closely enough to generate a narrow glint. The absence of observed and simulated glints is therefore preserved under this solar-motivated yaw alternative. This result shows that a fixed patch does not necessarily produce a glint during every pass. A strong contribution occurs only when the illumination, viewing, and attitude geometry brings the patch normal sufficiently close to the half vector. This result does not exclude every possible yaw attitude. It shows that the yaw configuration independently suggested by the solar array geometry does not cause either reference patch to produce a glint. A pass-dependent yaw could nevertheless alter the contributions of the main spacecraft surfaces and may account for some of the remaining differences between the simulated and observed broad trends.

The simulations for the additional passes reproduce broad variations similar to those in the observations, although their absolute brightness levels differ by less than approximately one magnitude. These offsets may result from the combined uncertainties in the empirical BRDF parameters, effective reflecting areas, unresolved spacecraft structures, the assumed attitude, and photometric calibration. Given these uncertainties, the differences are considered acceptable for the present qualitative comparison. The cross-pass analysis focuses primarily on the presence, absence, and timing of narrow specular features rather than on an exact reconstruction of the absolute brightness.

The cross-pass results show that the behavior of a localized patch depends strongly on the attitude and observation geometry. A fixed reflective region may produce a prominent glint in one pass but remain photometrically weak in another. A glint observed in a different pass may be produced by another spacecraft surface that satisfies the specular condition under that pass geometry. These results also show that glint geometry can provide useful auxiliary constraints on spacecraft attitude and component orientation, but only when interpreted together with other geometric information. The common rotation inferred from the July and October patch normals is close to the yaw independently suggested by the July solar array geometry. This numerical consistency makes pass-dependent yaw a plausible explanation, but does not uniquely establish it. The same patch normal relation could also be produced by a rotating component, while different components may generate the observed peaks in different passes. Cross-pass glint occurrence, absence, and systematic changes in inferred patch orientation can therefore be used to test the consistency of candidate attitude and component models. They do not provide a unique attitude solution, but they can narrow the range of plausible yaw configurations and reflective region orientations when combined with a global attitude model, solar array constraints, and multiple observation geometries.
\begin{table}[htbp]
\centering
\caption{Two-line element used for the additional Starlink-2706 passes.}
\label{tab:cross_pass_tles}
\begin{minipage}{0.94\textwidth}
\hrule height 0.4pt
\vspace{0.5em}
\noindent\textbf{2025 July 7 pass}
\begin{Verbatim}[fontsize=\scriptsize]
1 48481U 21040BF  25188.24032887  .00001684  00000-0  13188-3 0  9993
2 48481  53.0544 223.7639 0001128  78.9540 281.1576 15.06403563230621
\end{Verbatim}
\vspace{-0.2em}
\noindent\textbf{2025 April 22 pass}
\begin{Verbatim}[fontsize=\scriptsize]
1 48481U 21040BF  25111.60962897  .00023217  00000-0  15705-2 0  9994
2 48481  53.0542 207.7708 0001194  78.4896 281.6227 15.06445801219075
\end{Verbatim}
\vspace{-0.2em}
\hrule height 0.4pt
\end{minipage}
\end{table}

\begin{table}
\bc
\begin{minipage}[]{140mm}
\caption[]{Parameters of the additional localized specular patches constructed for the 2025 July 7 Starlink-2706 pass.\label{tab:additional_patches}}\end{minipage}
\setlength{\tabcolsep}{3pt}
\small
\resizebox{\textwidth}{!}{%
\begin{tabular}{lcccccc}
\hline\noalign{\smallskip}
Satellite Model & Patches & Normal Vector (body frame) & Size ($cm^2$) & $n$ & $\rho$ & $d$ \\
\hline\noalign{\smallskip}
Starlink-2706 & Patch 3 & $(+0.38621866,\ -0.34279669,\ +0.85634431)$ & 0.64 & 90000.0 & 0.45 & 0.02 \\
              & Patch 4 & $(+0.30273328,\ -0.33593794,\ +0.89190709)$ & 0.09 & 150000.0 & 0.45 & 0.02 \\
\noalign{\smallskip}\hline
\end{tabular}
}
\ec
\end{table}

\subsection{Interpretation of the localized specular patch results}
\label{sect:interpretation of the localized specular patch results}
Across the three case studies, the nominal global models describe the main brightness trend or repeated modulation, while several narrow observed glints remain absent or underestimated. The localized patches generate sharp brightness enhancements near the selected observed peak times and have little effect on the surrounding broad structure. The global model and the patches therefore describe different features of the light curve. The global model provides the main photometric baseline, while the patches represent selected narrow features that are missing from the simplified geometry.

The patch modification is not an empirical peak added directly to the light curve. Each patch is treated as a reflecting surface, and its flux is calculated with the same BRDF model as the nominal spacecraft surfaces. A patch produces a strong response only when it is illuminated, visible to the observer, and close to the specular reflection condition. The simulated glints therefore remain linked to the adopted spacecraft attitude and reflection geometry.

The timing of the selected glints is not predicted independently. Each patch normal is constructed from the half vector at an observed peak time. The patch is therefore oriented to satisfy the specular condition near that time under the adopted attitude model. The experiment shows that a localized reflective region with a suitable body frame orientation can reproduce the selected glint within the forward model. It does not show that the model can predict the time of an unknown glint.

Two patches were sufficient for each of the three light curves, but this number has no direct physical meaning. The patches were added sequentially until the principal missing glints could be represented. This procedure does not establish that two is the minimum or unique number of patches, nor does it imply that each spacecraft contains exactly two relevant reflecting components.

A single patch can also generate more than one glint. Its normal remains fixed in the spacecraft body frame, but its direction relative to the Sun and observer changes as the spacecraft moves or rotates. The same patch may therefore approach the time dependent half vector at several times. This behavior explains why the ChinaSat 18 and TOPEX/Poseidon simulations contain additional narrow peaks that are not evident in the observations. These additional peaks show the limitations of the idealized patch model. Each modeled patch is planar, fixed to the spacecraft body, and available to reflect light throughout the simulation. A real reflecting region may be shadowed or occluded during part of the rotation. It may also be curved or located on an articulated component, so its orientation and visibility may differ from those of the fixed planar patch used in the model. Errors in the adopted attitude evolution may also shift the time at which the specular condition is reached. Any of these effects could suppress or alter a glint that appears in the simplified simulation.

The constructed patch normal and the adjusted area and BRDF parameters have different physical interpretations. Different combinations of patch area and BRDF parameters may produce similar peak profiles. These quantities should therefore be interpreted as effective parameters rather than measurements of the dimensions or material properties of the actual reflecting structure. The constructed patch normal has a more direct geometric interpretation. Under the adopted attitude model, it provides one possible orientation of a localized reflective region capable of producing the selected glint. It does not uniquely determine the orientation of an actual spacecraft component because the true attitude and the physical source of the glint remain uncertain.

\begin{figure}[!htbp]
   \centering
   \includegraphics[width=\textwidth, angle=0]{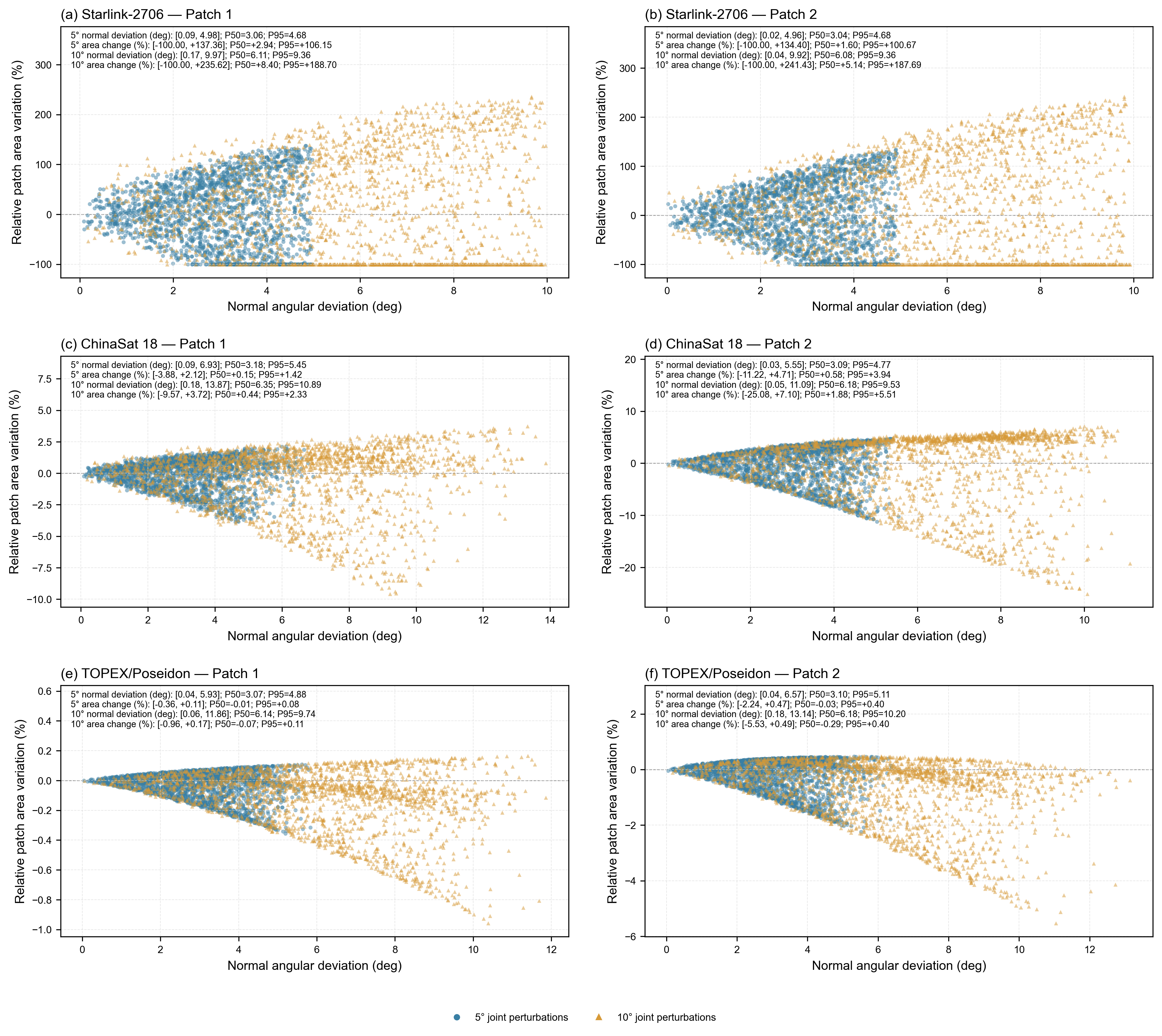}
   \caption{Sensitivity of the inferred patch normals and effective areas to joint rotation parameter perturbations for (a, b) Starlink-2706, (c, d) ChinaSat 18, and (e, f) TOPEX/Poseidon. The left and right panels of each row correspond to Patch 1 and Patch 2, respectively. Blue circles and orange triangles represent the $5^\circ$ and $10^\circ$ perturbation levels. The horizontal axis shows the angular deviation of the reconstructed patch normal from its nominal direction, while the vertical axis shows the relative change in the independently fitted effective patch area. The BRDF parameters and observation geometry are held fixed. The annotations give the minimum, maximum, medians (P50), and 95th percentiles (P95) of the normal angular deviations and relative area variations. A relative area change of $-100\%$ corresponds to a zero area solution under the adopted non-negative fitting criterion. }
   \label{Fig8}
   \end{figure}

\begin{figure}[!htbp]
   \centering
   \includegraphics[width=\textwidth, angle=0]{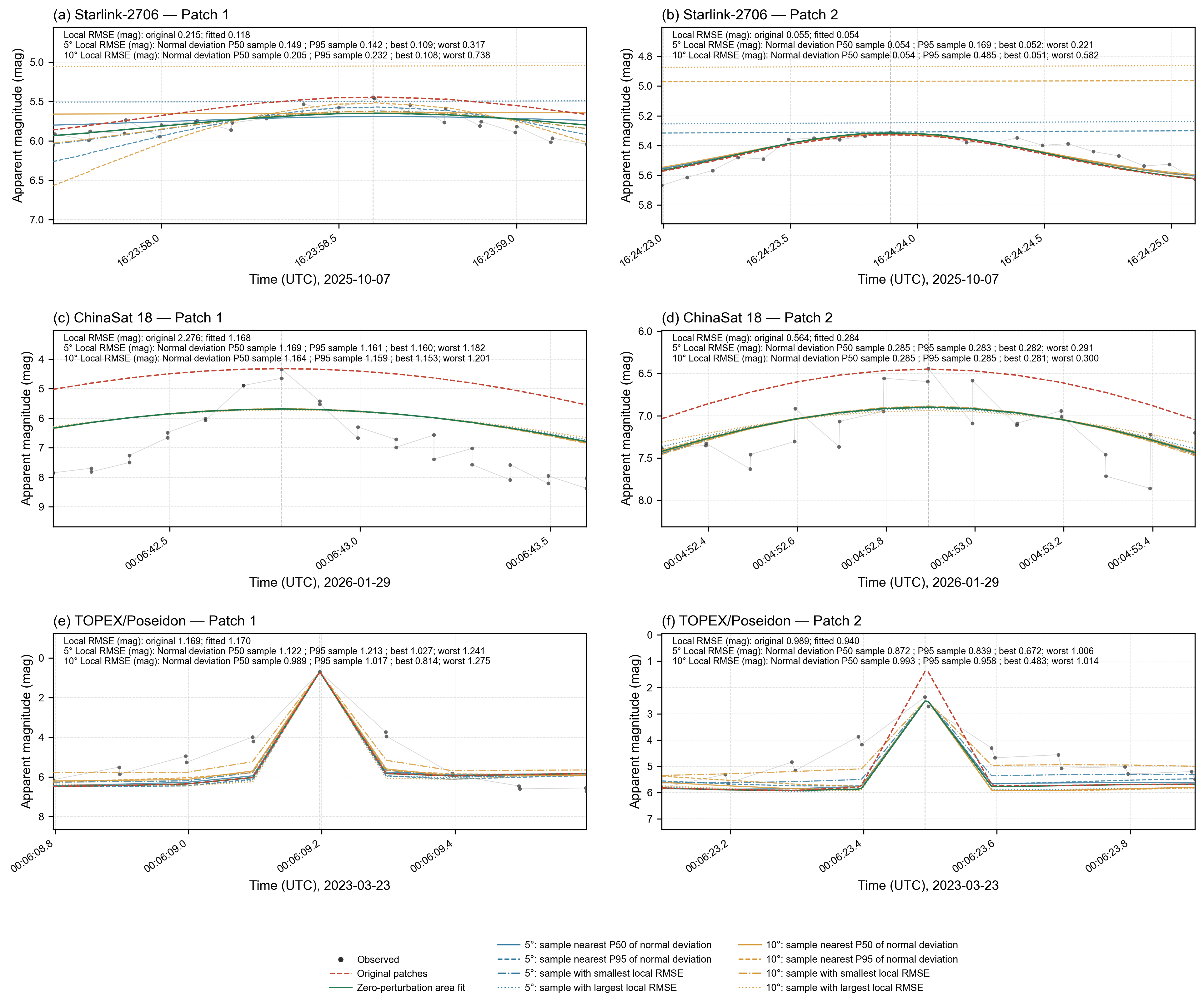}
   \caption{Comparison of the observed and simulated light curves within the selected glint windows under joint rotation parameter perturbations. Panels (a, b), (c, d), and (e, f) correspond to the two patches of Starlink-2706, ChinaSat 18, and TOPEX/Poseidon, respectively. Black points represent the MMT-9 observations, the red dashed curves show the original patch-modified models, and the green solid curves show the zero-perturbation models with refitted patch areas. Blue and orange curves represent selected realizations from the $5^\circ$ and $10^\circ$ perturbation levels, respectively. For each level, the selected realizations correspond to normal deviations nearest the median (P50) and 95th percentile (P95), and to the smallest and largest local RMSE values. The corresponding line styles are indicated in the legend. The local RMSE values are provided in each panel. }
   \label{Fig9}
   \end{figure}

Using the 2,000 perturbed configurations at each perturbation level from the preceding rotation parameter perturbation analysis, we further examine the sensitivity of the inferred patch normals and effective areas to deviations in the adopted rotation parameters. Since the original patch areas were determined empirically, we first refit the effective areas under the nominal attitude configuration using non-negative least squares to establish a consistent reference for comparison. For each perturbed configuration, the patch normals were recalculated at the selected observed peak times, and the effective areas were independently refitted within the corresponding glint windows, while keeping the patch BRDF parameters and observation geometry fixed. As shown in Figure~\ref{Fig8}, the 95th percentile angular deviations of the patch normals range from $4.68^\circ$ to $5.45^\circ$ and from $9.36^\circ$ to $10.89^\circ$ for the two perturbation levels, respectively. The effective areas exhibit strongly target-dependent variations, with much larger changes for Starlink-2706 than for ChinaSat 18 and TOPEX/Poseidon. The local light curve comparisons in Figure~\ref{Fig9} further show that relatively stable area estimates do not necessarily imply equally stable or accurate reconstructions of the observed glint profiles. These results quantify the sensitivity of the inferred patch parameters and their photometric responses to deviations in the adopted rotation parameters.
%

Finally, each patch configuration is constructed for one light curve under one adopted attitude and observation geometry. The cross-pass analysis in Section~\ref{sect:cross-pass consistency analysis} shows that a fixed patch may produce a prominent glint in one pass but remain far from the specular condition in another. It also shows that differences between patch normals inferred from different passes may result from different reflective regions, the motion of a moving component, or an unmodeled change in spacecraft attitude. The analysis therefore tests the geometric consistency of the patch representation across passes, but it does not uniquely identify persistent physical structures or provide an independent attitude solution.

\subsection{Model limitations}
\label{sect:model limitations}
Although the proposed forward photometric model successfully reproduces the overall evolution of the measured light curves and, after the introduction of localized specular patches, generates transient glints similar to those observed, several limitations affect both the accuracy and the physical interpretation of the simulations. There are multiple factors that influence satellite brightness and contribute to their complex light curves. These may include the orientation of the satellite during the pass, it’s physical size, structure and the materials that it is made of (\citealt{Qashoa2023},\citealt{Piergentili2021},\citealt{Fankhauser2023}). Such information is rarely available with sufficient accuracy, particularly for inactive, anomalous, or commercial spacecraft.

The adopted attitude configurations are simplified descriptions of the spacecraft motion during the selected observations. For the nominal "on station" configuration considered here, the Starlink v1.5 chassis is assumed to point toward nadir, with the solar array approximately perpendicular to the chassis. This configuration may not apply during orbit raising, orbit lowering, or other off nominal operations. Such cases are not represented in the present model. For inactive or anomalous spacecraft the actual rotational state is generally unknown. The fixed-axis rotation models adopted for ChinaSat 18 and TOPEX/Poseidon provide simplified descriptions intended to capture the main temporal organization of the measured light curves. No formal attitude inversion was performed. These configurations should therefore be regarded as effective global baselines rather than unique estimates of the actual attitude states.

The spacecraft geometries are simplified box-wing representations that do not capture the full structural complexity of real satellites. Many small-scale components, including antennas, thermal blankets, brackets, and other appendages, are omitted from the models. The solar arrays are represented as ideal planar surfaces with prescribed orientations. Actual arrays may be inclined or deformed. These differences alter their surface normals and the resulting reflection geometry. In addition, mutual shadowing between spacecraft surfaces is neglected. A surface may satisfy the specular condition but remain unilluminated or hidden from the observer because of another spacecraft structure. This limitation is particularly important for the localized patches. It provides a possible explanation for simulated glints that are absent from the measured light curves. Explicit visibility and shadowing calculations would be needed to determine whether a candidate reflective region can contribute at every geometrically allowed time.

The BRDF parameters are assigned from public material descriptions and empirical adjustment rather than direct measurements of the modeled spacecraft surfaces. They should be treated as effective descriptions of the required reflection behavior. The same applies to the patch parameters. Agreement with an observed peak does not demonstrate that the assumed patch has the same area or material properties as the actual reflecting structure.

A further limitation is the partial degeneracy between spacecraft attitude and surface reflectance (\citealt{Holzinger2014}). For a fixed global geometry, the attitude determines how the illumination and viewing angles of each surface evolve with time, while the BRDF determines the reflected flux at those angles. Over a single light curve, changes in the initial attitude or angular velocity may be partly compensated by changes in the effective BRDF parameters. Different combinations of attitude and reflectance parameters can therefore produce similar overall photometric behavior. The configurations adopted for ChinaSat 18 and TOPEX/Poseidon should consequently be regarded as effective descriptions of the observed morphology rather than unique estimates of their physical attitude states. Reducing this ambiguity will require independent constraints on either the spacecraft attitude or its surface reflectance. Observations from multiple passes and viewing geometries would provide additional constraints on the attitude and BRDF parameters and help reduce the ambiguity present in a single light curve.

\section{Conclusion}
\label{sect:conclusion}
This paper develops an observation-guided coarse-to-local approach for spacecraft light curve modeling under incomplete prior information. A simplified global model is used to describe the dominant brightness trend or repeated structure, while localized highly specular patches represent selected glints that are absent from the nominal geometry. Applications to Starlink-2706, ChinaSat 18, and TOPEX/Poseidon show that the local modification can reconstruct narrow brightness enhancements without substantially altering the principal light curve morphology.

The results support a separation between global and localized photometric structure. The main temporal behavior can be represented by the principal spacecraft surfaces and an effective attitude configuration, whereas some short-duration glints require additional local reflection structure. The cross-pass analysis of Starlink-2706 further shows that a fixed patch may produce a glint in one pass but remain weak in another because the specular condition is not satisfied. Systematic changes in the patch normals inferred from different passes may also provide auxiliary constraints on pass-dependent yaw or component orientation. The patches should be interpreted as effective representations of unresolved reflective regions under the adopted attitude and observation geometry. They do not provide unique identifications of physical components, and the reconstructed glint times are not independent predictions.

The significance of this approach lies in how model complexity is introduced. Detailed local structure is added only where the nominal global model cannot represent the observation. This avoids both relying entirely on an overly simplified box-wing model and requiring a complete high-fidelity spacecraft description from the outset. The resulting framework provides a practical and physically interpretable intermediate representation for commercial, anomalous, and inactive spacecraft, for which detailed geometric, dynamical, and optical information is often unavailable.

\begin{acknowledgements}
This work was supported by the National Natural Science Foundation of China under Grants Nos. 12373086 and 12293034, and the "Yunnan Revitalization Talent Support Program" in Yunnan Province. This study makes use of publicly accessible photometric data from the MMT-9 satellite archive; we thank the MMT-9 team for developing and operating this open database. We also gratefully acknowledge the assistance of ChatGPT with English translation during the preparation of this manuscript.
\end{acknowledgements}

\bibliographystyle{raa}
\bibliography{ms2026-0520}

@inproceedings{Frueh2021,
  author    = {Frueh, Carolin and Howell, Kathleen and DeMars, Kyle J. and Bhadauria, Surabhi and Gupta, M.},
  title     = {Cislunar Space Traffic Management: Surveillance Through Earth--Moon Resonance Orbits},
  booktitle = {Proceedings of the 8th European Conference on Space Debris},
  editor    = {Flohrer, T. and Lemmens, S. and Schmitz, F.},
  year      = {2021},
  publisher = {ESA Space Debris Office},
  address   = {Darmstadt, Germany},
  note      = {{SDC8-paper261}},
  url       = {https://conference.sdo.esoc.esa.int/proceedings/sdc8/paper/261}
}

@article{Qashoa2023,
author = {{Qashoa}, Randa and {Lee}, Regina},
title = "{Classification of Low Earth Orbit (LEO) Resident Space Objects' (RSO) Light Curves Using a Support Vector Machine (SVM) and Long Short-Term Memory (LSTM)}",
journal = {Senso},
year = 2023,
month = jul,
volume = {23},
number = {14},
eid = {6539},
pages = {6539},
doi = {10.3390/s23146539},
adsurl = {https://ui.adsabs.harvard.edu/abs/2023Senso..23.6539Q}
}

@inproceedings{Spurbeck2018,
  author    = {Spurbeck, Justin and Jah, Moriba K. and Kucharski, Daniel and Bennett, James C. S. and Webb, James G.},
  title     = {Satellite Characterization, Classification, and Operational Assessment via the Exploitation of Remote Photoacoustic Signatures},
  booktitle = {Proceedings of the Advanced Maui Optical and Space Surveillance Technologies Conference},
  editor    = {Ryan, S.},
  year      = {2018},
  pages     = {104},
  publisher = {Maui Economic Development Board},
  address   = {Maui, HI},
  url       = {https://amostech.com/TechnicalPapers/2018/NROC/Spurbeck.pdf}
}

@article{Spurbeck2021,
author = {Spurbeck, Justin and Jah, Moriba K. and Kucharski, Daniel and Bennett, James C. S. and Webb, James G.},
title   = {Near Real Time Satellite Event Detection, Characterization, and Operational Assessment Via the Exploitation of Remote Photoacoustic Signatures},
journal = {JAnSc},
volume  = {68},
pages   = {197--224},
year    = {2021},
doi     = {10.1007/s40295-021-00252-5}
}

@inproceedings{Matsushita2019,
  author    = {Matsushita, Y. and Arakawa, R. and Yoshimura, Y. and Hanada, T.},
  title     = {Light Curve Analysis and Attitude Estimation of Space Objects Focusing on Glint},
  booktitle = {First International Orbital Debris Conference},
  series    = {LPI Contributions},
  volume    = {2109},
  year      = {2019},
  eid       = {6091},
  pages     = {6091},
  publisher = {Lunar and Planetary Institute}
}

@article{Piergentili2021,
author = {Piergentili, Fabrizio and Zarcone, Gaetano and Parisi, Leonardo and Mariani, Lorenzo and Hossein, Shariar Hadji and Santoni, Fabio},
title = {LEO Object’s Light-Curve Acquisition System and Their Inversion for Attitude Reconstruction},
journal = {Aeros},
volume = {8},
year = {2021},
number = {1},
article-number = {4},
pages = {4},
url = {https://www.mdpi.com/2226-4310/8/1/4},
issn = {2226-4310},
doi = {10.3390/aerospace8010004}
}

@article{Fankhauser2023,
author = {{Fankhauser}, Forrest and {Tyson}, J. Anthony and {Askari}, Jacob},
title = "{Satellite Optical Brightness}",
journal = {\aj},
year = 2023,
month = aug,
volume = {166},
number = {2},
eid = {59},
pages = {59},
doi = {10.3847/1538-3881/ace047},
archivePrefix = {arXiv},
eprint = {2305.11123},
primaryClass = {astro-ph.IM},
adsurl = {https://ui.adsabs.harvard.edu/abs/2023AJ....166...59F}
}

@article{Karpov2016,
author  = {Karpov, S. and Katkova, E. and Beskin, G. and Biryukov, A. and Bondar, S. and Davydov, E. and Ivanov, E. and Perkov, A. and Sasyuk, V.},
title   = {Massive Photometry of Low-Altitude Artificial Satellites on {Mini-Mega-TORTORA}},
journal = {RMxAC},
year    = {2016},
volume  = {48},
pages   = {112--113},
doi     = {10.22201/ia.14052059p.2016.48.27},
issn    = {1405-2059},
url     = {https://astronomia.unam.mx/journals/rmxac/article/view/2016rmxac..48..112k}
}

@article{Ashikhmin2000,
author = {Michael Ashikhmin and Peter Shirley},
title = {An Anisotropic Phong BRDF Model},
journal = {J. Graph. Tools},
volume = {5},
number = {2},
pages = {25--32},
year = {2000},
publisher = {Taylor \& Francis},
doi = {10.1080/10867651.2000.10487522},
URL = { https://doi.org/10.1080/10867651.2000.10487522},
eprint = { https://doi.org/10.1080/10867651.2000.10487522}
}

@article{Schlick1994,
  author  = {Schlick, Christophe},
  title   = {An Inexpensive {BRDF} Model for Physically--Based Rendering},
  journal = {Comput. Graph. Forum},
  year    = {1994},
  volume  = {13},
  number  = {3},
  pages   = {233--246},
  doi     = {10.1111/1467-8659.1330233}
}

@article{Kudak2024,
author = {{Kudak}, Viktor and {Perig}, Vasyl and {Dzhumelia}, Viktor and {Kryoka}, Oleksandr},
title = "{Modeling of Resident Space Object Light Curves with Blender Software}",
journal = {ArtSa},
year = 2024,
month = jul,
volume = {59},
number = {2},
pages = {42--54},
doi = {10.2478/arsa-2024-0003},
adsurl = {https://ui.adsabs.harvard.edu/abs/2024ArtSa..59...42K}
}

@article{Kudak2017,
author = {{Kudak}, V.~I. and {Epishev}, V.~P. and {Perig}, V.~M. and {Neybauer}, I.~F.},
title = "{Determining the orientation and spin period of TOPEX/Poseidon satellite by a photometric method}",
journal = {AstBu},
year = 2017,
month = jul,
volume = {72},
number = {3},
pages = {340--348},
doi = {10.1134/S1990341317030233},
adsurl = {https://ui.adsabs.harvard.edu/abs/2017AstBu..72..340K}
}

@misc{Spacex2022,
  author = {{SpaceX}},
  year = {2022},
  title = {Brightness Mitigation Best Practices for Satellite Operators},
  howpublished = {\url{https://api.starlink.com/public-files/BrightnessMitigationBestPracticesSatelliteOperators.pdf}}
}

@incollection{Wertz1978,
author="Wertz, James R.",
editor="Wertz, James R.",
title="Attitude Prediction",
bookTitle="Spacecraft Attitude Determination and Control",
year="1978",
publisher="Springer Netherlands",
address="Dordrecht",
pages="558--587",
series = {Astrophysics and Space Science Library},
volume = {73},
isbn="978-94-009-9907-7",
doi="10.1007/978-94-009-9907-7_17",
url="https://doi.org/10.1007/978-94-009-9907-7_17"
}

@book{Markley2014,
author    = {Markley, F. Landis and Crassidis, John L.},
title     = {Fundamentals of Spacecraft Attitude Determination and Control},
series    = {Space Technology Library},
volume    = {33},
publisher = {Springer},
address   = {New York, NY},
year      = {2014},
doi       = {10.1007/978-1-4939-0802-8}
}

@inproceedings{Duvenhage2013,
author = {Duvenhage, B. and Bouatouch, K. and Kourie, D. G.},
title = {Numerical verification of bidirectional reflectance distribution functions for physical plausibility},
year = {2013},
isbn = {9781450321129},
publisher = {Association for Computing Machinery},
address = {New York, NY, USA},
url = {https://doi.org/10.1145/2513456.2513499},
doi = {10.1145/2513456.2513499},
booktitle = {Proceedings of the South African Institute for Computer Scientists and Information Technologists Conference},
pages = {200--208},
numpages = {9},
editor = {McNeill, John and Bradshaw, Karen L.
          and Machanick, Philip and Tsietsi, Mosiuoa},
location = {East London, South Africa},
series = {SAICSIT '13}
}

@article{Holzinger2014,
author = {Holzinger, Marcus J. and Alfriend, Kyle T. and Wetterer, Charles J. and Luu, K. Kim and Sabol, Chris and Hamada, Kris},
title = {Photometric Attitude Estimation for Agile Space Objects with Shape Uncertainty},
journal = {JGCD},
volume = {37},
number = {3},
pages = {921--932},
year = {2014},
doi = {10.2514/1.58002},
URL = {https://doi.org/10.2514/1.58002},
eprint = {https://doi.org/10.2514/1.58002},
}

@article{Wetterer2009,
author = {Wetterer, Charles J. and Jah, Moriba},
title = {Attitude Determination from Light Curves},
journal = {JGCD},
volume = {32},
number = {5},
pages = {1648--1651},
year = {2009},
doi = {10.2514/1.44254},
URL = {https://doi.org/10.2514/1.44254},
eprint = {https://doi.org/10.2514/1.44254}
}

@article{Coder2018,
author = {Coder, Ryan D. and Holzinger, Marcus J. and Jah, Moriba K.},
title = {Space-Object Active Control Mode Inference Using Light Curve Inversion},
journal = {JGCD},
volume = {41},
number = {1},
pages = {88--100},
year = {2018},
doi = {10.2514/1.G002224},
URL = {https://doi.org/10.2514/1.G002224},
eprint = {https://doi.org/10.2514/1.G002224},
}

@article{Wiersema2022,
  author  = {Wiersema, Klaas and Chote, Paul and Marchant, Jonathan and Covino, Stefano and Maund, Justyn R. and Agathanggelou, Alexander and Feline, William and George, Simon and Privett, Grant and Simmons, Brooke and Steele, Iain A.},
  title   = {Short Timescale Imaging Polarimetry of Geostationary Satellite {Thor-6}: The Nature of Micro-Glints},
  journal = {AdSpR},
  year    = {2022},
  volume  = {70},
  number  = {10},
  pages   = {3003--3015},
  doi     = {10.1016/j.asr.2022.07.034}
}

@inproceedings{Hall2013,
  author    = {Hall, Doyle and Kervin, Paul},
  title     = {Analysis of Faint Glints from Stabilized {GEO} Satellites},
  booktitle = {Proceedings of the Advanced Maui Optical and Space Surveillance Technologies Conference},
  editor    = {Ryan, S.},
  year      = {2013},
  eid       = {E34},
  pages     = {E34},
  publisher = {Maui Economic Development Board},
  address   = {Maui, HI},
  url       = {https://amostech.com/TechnicalPapers/2013/NROC/HALL.pdf},
  adsurl    = {https://ui.adsabs.harvard.edu/abs/2013amos.confE..34H}
}

@article{Lu2024,
AUTHOR = {Lu, Yao},
TITLE = {BRDF-Based Photometric Modeling of LEO Constellation Satellite from Massive Observations},
JOURNAL = {Univ},
VOLUME = {10},
YEAR = {2024},
NUMBER = {5},
ARTICLE-NUMBER = {215},
PAGES = {215},
URL = {https://www.mdpi.com/2218-1997/10/5/215},
ISSN = {2218-1997},
DOI = {10.3390/universe10050215}
}

@inproceedings{Meyer2024,
  author    = {Meyer, Tristan and Keil, Denise and Traub, Daniel and Scharring, Stefan and Riede, Wolfgang and Dekorsy, Thomas and Nussbaum, Max and Lengowski, Michael and Schweigert, Robin and Klinkner, Sabine},
  title     = {High-Fidelity Light Curve Simulation and Validation Using Empirical Data},
  booktitle = {Proceedings of the 2024 Advanced Maui Optical and Space Surveillance Technologies Conference},
  editor    = {Ryan, S.},
  year      = {2024},
  pages     = {1523--1536},
  publisher = {Maui Economic Development Board},
  address   = {Maui, HI},
  url       = {https://elib.dlr.de/207182/}
}

@inproceedings{Willison2015,
  author    = {Willison, Alex and B{\'e}dard, Donald},
  title     = {Light Curve Simulation Using Spacecraft {CAD} Models and Empirical Material Spectral {BRDFs}},
  booktitle = {Proceedings of the Advanced Maui Optical and Space Surveillance Technologies Conference},
  editor    = {Ryan, S.},
  year      = {2015},
  eid       = {101},
  pages     = {101},
  publisher = {Maui Economic Development Board},
  address   = {Maui, HI},
  adsurl = {https://ui.adsabs.harvard.edu/abs/2015amos.confE.101W},
}

@inproceedings{Hinks2016,
author = {Joanna C. Hinks and John L. Crassidis},
title = {Angular Velocity Bounds via Light Curve Glint Duration},
booktitle = {AIAA Guidance, Navigation, and Control Conference},
publisher = {AIAA},
address   = {Reston, VA},
note      = {{AIAA Paper 2016-0627}},
year = {2016},
doi = {10.2514/6.2016-0627},
URL = {https://arc.aiaa.org/doi/abs/10.2514/6.2016-0627}
}

\label{lastpage}

\end{document}